\documentclass[prd,preprintnumbers,superscriptaddress,amsmath,amssymb,nofootinbib,twocolumn,floatfix]{revtex4-2}

\usepackage{graphicx}
\usepackage{dcolumn}
\usepackage{bm}
\usepackage{orcidlink}

\begin{document}

\preprint{APS/123-QED}
\preprint{KCL-PH-TH-2026-29}

\title{Parameter Estimation of Compact Binary Coalescence Triggers with Sub-solar Mass Components in the Second Part of LIGO-Virgo-KAGRA’s Fourth Observing Run}

\author{Andres Santiago Villares Guanga,\orcidlink{0000-0003-2864-3967}} 
 \email{andres.villaresguanga@oca.eu}
  \affiliation{
 Université Côte d’Azur, Observatoire de la Côte d’Azur, CNRS, Laboratoire Artemis, 06300 Nice, France}

\author{Nelson Christensen,\orcidlink{0000-0002-6870-4202}}
 \email{nelson.christensen@oca.eu}
 \affiliation{
 Université Côte d’Azur, Observatoire de la Côte d’Azur, CNRS, Laboratoire Artemis, 06300 Nice, France}
 
 \author{Neil Cornish,\orcidlink{0000-0002-7435-0869}}
 \email{ncornish@montana.edu}
 \affiliation{eXtreme Gravity Institute, Department of Physics,
Montana State University, Bozeman, MT 59717, USA}

\author{Florian K\"{u}hnel,\orcidlink{0000-0002-1528-1920}}
 \email{fkuehnel@mpp.mpg.de}
 \affiliation{
Max Planck Institute for Physics, Boltzmannstr. 8, 85748 Garching, Germany}
 
\author{Mairi Sakellariadou,\orcidlink{0000-0002-2715-1517}}
\email{mairi.sakellariadou@kcl.ac.uk}
\affiliation{Theoretical Particle Physics and Cosmology Group, Physics Department, King’s College London,
University of London, Strand, London WC2R 2LS, United Kingdom\\ }
\affiliation{
 Université Côte d’Azur, Observatoire de la Côte d’Azur, CNRS, Laboratoire Artemis, 06300 Nice, France}

\date{\today}

\begin{abstract}
The LIGO-Virgo-KAGRA collaboration has reported the results of its search for compact binary coalescence with sub-solar mass components in data from the second part of the fourth observing run O4b. No detection candidates were identified, but the three most significant triggers were reported. We present the results of Bayesian parameter inference on these triggers, together with a data quality study and a signal injection study. For one trigger (at 2024-12-29 13:52:36.83 UTC), the parameter estimation is consistent with a binary with a sub-solar mass secondary component of $m_2 \sim 0.43 \, \textup{M}_\odot$ and a primary component of $m_1 \sim 1.13 \, \textup{M}_\odot$. This trigger lies in good quality data, and its network signal-to-noise ratio is above the value of $\sim 7.8$ that our injection study shows is needed to recover sub-solar mass parameters. 
For a second trigger, the parameter estimation did not recover results consistent with the search pipeline values, and the data show non-stationary noise features close to the merger time.
The third trigger was observed with LIGO Livingston and Virgo but not with LIGO Hanford; Virgo has the largest signal-to-noise ratio. The antenna response of the detector network for the third trigger is examined at the sky position inferred from the parameter estimation.  The combined analysis recovers the search pipeline parameter values, but the Virgo data alone give a different mass ratio and contain noise transients. The antenna response of the network does not explain the absence of a signal in LIGO Hanford, so we consider this third trigger more likely to be of instrumental origin. 
Our analysis has not raised the detection confidence for the first trigger, but we do produce parameter estimation results that are consistent with the results from the search pipeline. 

\end{abstract}

\maketitle



\section{Introduction} \label{sec:intro}
The LIGO-Virgo-KAGRA (LVK) collaboration~\cite{LIGOScientific:2014pky,VIRGO:2014yos,KAGRA:2020tym} has reported around 390 detections of gravitational waves from merging binary systems ~\cite{LIGOScientific:2026wfs} across observing runs O1 through O4b~\cite{LIGOScientific:2026sit}. The population of merging systems is dominated by binary black hole (BBH) mergers, but also includes binary neutron stars (BNS)~\cite{LIGOScientific:2017vwq,LIGOScientific:2020aai}, and neutron star–black hole mergers (NSBH)~\cite{LIGOScientific:2021qlt,LIGOScientific:2024elc,LIGOScientific:2020zkf}. Every confident detection to date involved compact components with masses above $1\,\text{M}_{\odot}$.

The observation of a compact binary coalescence with a sub-solar mass component would mark a breakthrough in physics and cosmology. Ordinary stellar evolution is not expected to produce a black hole below one solar mass. Conventional nuclear equations of state allow cold neutron stars in this mass range~\cite{Haensel:2002yp}, although forming such a light remnant would require an unusual channel, such as fragmentation of a self-gravitating collapsar disc ~\cite{Kasliwal:2025keb,Baibhav:2026iny}. A subsolar component identified as a black hole would therefore be a particularly interesting primordial black hole (PBH) candidate ~\cite{Carr:2023tpt, Hawking:1971ei, Carr:1974nx}. The temporary softening of the cosmic equation of state during the QCD crossover lowered the threshold for the collapse of primordial overdensities on scales corresponding to roughly one solar mass~\cite{Carr:2021kxo, Musco:2024dak}. For a sufficiently broad spectrum of primordial fluctuations, the resulting PBH mass distribution can extend well below one solar mass. Alternatively, sub-solar mass black holes could be produced through the gravitational collapse of dark matter halos within dissipative dark matter models~\cite{Shandera:2018xkn,Singh:2020wiq}.

Targeted searches for sub-solar-mass compact binaries date back to the initial LIGO runs~\cite{abbott2005search, abbott2008search} and were carried forward across the first three observing runs~\cite{SSM1, LIGOScientific:2019kan, LIGOScientific:2021job, lvk2023search}. During the first part of the fourth observing run, the LVK sub-solar mass search reported no detection candidates but presented the seven most significant triggers~\cite{LIGOScientific:2026XXX}. Bayesian parameter estimation on the most significant O4a triggers showed that three of the triggers, if real, they may contain at least one sub-solar mass component~\cite{christensen:2026parameter}. The LVK presented the results of the sub-solar mass search in the O4b data, which in contrast to O4a, included Virgo data~\cite{abac:2026ssmsearch}. No statistically significant detection candidates were reported. However, the three most significant triggers were presented, along with their corresponding component masses, spins, and signal-to-noise ratio (SNR).

In this paper, Bayesian parameter inference~\cite{Christensen:2022bxb} is performed on the three most significant triggers reported in the LVK sub-solar mass search of O4b data~\cite{abac:2026ssmsearch}. The analysis is performed using the parameter inference method of Cornish~\cite{Cornish:2021wxy} and the methodology of Christensen et al.~\cite{christensen:2026parameter}. Following the methodology of the O4a analysis, the data from the contributing detectors are analyzed together and individually in order to test the consistency of the parameter estimation results. The LIGO Hanford (H) and LIGO Livingston (L) data are used for the first two triggers, while for the third trigger, the L and Virgo (V) data are analyzed together, as well as individually. In order to understand the ability to recover the parameters of a low mass compact binary, a signal injection study is performed. The long duration of these low mass signals within the frequency band of the detectors requires the analysis of long stretches of data, so the data quality of each trigger is examined. 

The third trigger is associated with only two of the three operating detectors, L and V. To investigate this, the antenna response function for H, L, and V are calculated for the sky positions inferred from the parameter estimation at the GPS time of the trigger. The plus and the cross polarization responses, $F_{+}$ and $F_{\times}$, are presented together with the effective antenna response $F_{\rm eff} = \sqrt{F_{+}^2  + F_{\times}^2}$ in order to assess the consistency of the detector network with the observed SNR distribution. 

There have been non-LVK searches of LIGO and Virgo data for sub-solar mass produced signals~\cite{Phukon:2021cus,Nitz:2021mzz,Kacanja:2026byy,LIGOScientific:2026kef}. We note that other groups have also done parameter estimation studies on potential sub-solar mass candidates in LIGO-Virgo O2~\cite{Morras:2023jvb} and O3 data~\cite{Prunier:2023uoo}.

The paper is structured as follows. The triggers studied are presented in Sec.~\ref{sec:candidates}. The parameter estimation methods are described in Sec.~\ref{sec:methods}. Our parameter estimation results are given in Sec.~\ref{sec:results}, including the results on single detector data in Sec.~\ref{subsec:single-det-results}. 
A signal injection study is presented in Sec.~\ref{sec:inj}. The data quality study is described in Sec.~\ref{sec:dq}.
The antenna response of the detectors is examined in Sec.~\ref{sec:antenna}.  Our conclusions are presented in Sec.~\ref{sec:conclusions}.

\section{Candidate List} \label{sec:candidates}

The LVK searched the O4b data for compact binary coalescences with at least one sub-solar mass object using the GstLAL~\cite{Hanna:2022zpk,Joshi:2025zdu,Joshi:2025nty}, MBTA~\cite{Aubin:2020goo,Allene:2025saz} and PyCBC~\cite{Davies:2020tsx,LIGOScientific:2025yae} pipelines~\cite{abac:2026ssmsearch}. The analyzed data cover the observing period from 2024 April 10 15:00:00 UTC to 2025 January 28 17:00:00 UTC, along with the preceding engineering run starting on 2024 March 20 15:00:00 UTC, during which both LIGO interferometers and Virgo operated coincidently~\cite{LIGOScientific:2026sit}. The LVK O4b search focused on binaries with a primary mass (detector frame) $m_{1}$ between $0.2 \, \textup{M}_\odot$ and $10 \, \textup{M}_\odot$, a secondary mass (detector frame)  $m_{2}$ between $0.2 \, \textup{M}_\odot$ and $1 \, \textup{M}_\odot$, and a mass ratio $q=m_{2}/m_{1} (m_{2}\leq m_{1})$ between 0.1 and 1.0. To cover this parameter space, the pipelines employ template banks containing over $3.5\times10^{6}$ templates for GstLAL, over $2.3\times10^{6}$ for MBTA, and $2.6\times10^{6}$ for PyCBC~\cite{hanna2025template, brown2013template}. The pipelines differ in the waveform approximants used for the bank and for matched filtering. GstLAL uses IMRPhenomD waveforms~\cite{Khan:2015jqa,Husa:2015iqa} for the template bank, and TaylorF2~\cite{Buonanno:2009zt,Boyle:2009dg} or SEOBNRv4ROM~\cite{Buonanno:2009zt,PhysRevD.101.124040} for matched filtering, depending on the chirp mass. MBTA constructs templates with TaylorF2~\cite{Buonanno:2009zt,Boyle:2009dg}, and performs the matched filtering with the SpinTaylorT4~\cite{Isoyama2020} or IMRPhenomTP~\cite{estelles2021phenomenological}, depending on the total mass. For PyCBC, the template bank is made using TaylorF2, and uses TaylorF2 or SEOBNRv4ROM for matched filtering. Further details are given in~\cite{abac:2026ssmsearch}.

No significant compact binary coalescence candidate containing a sub-solar mass component was reported by any of the three search pipelines. However, the three most significant triggers, with false alarm rates below 2 per year were reported. These are presented in Table~\ref{tab:table_triggers}. All three detectors were operating at the time of each trigger. The detectors listed in the table are those that contribute to the significance of the trigger, whose SNR exceeds the minimum pipeline threshold of 4.0 for GstLAL and 4.4 for MBTA~\cite{abac:2026ssmsearch}.

\begin{table*}
\caption{\label{tab:table_triggers} The three unique triggers from the LVK O4b sub-solar mass search~\cite{abac:2026ssmsearch}. These are the triggers with a false alarm rate less than two per year. The events are ordered by the false alarm rate (FAR).}
\begin{ruledtabular}
\begin{tabular}{ccccccc}
 Time&Primary mass $m_{1}$&Secondary mass $m_{2}$&Chirp mass&Detectors
&Network SNR&FAR \\ 
(UTC)& Detector Frame ($\textup{M}_\odot$)&Detector Frame ($\textup{M}_\odot$)&Detector Frame ($\textup{M}_\odot$) & & & yr$^{-1}$ \\ \hline
2024-12-29 13:52:36.83&1.04&0.49 & 0.613 & HL &10.2&0.0043 \\
2024-04-22 21:35:13.42&5.28&0.85& 1.713 & HL &9.74&0.015 \\
2025-01-02 09:44:02.30&0.32&0.23& 0.236 & LV& 10.6 & 1.3
\end{tabular}
\end{ruledtabular}
\end{table*}

\section{Methods}\label{sec:methods}

The Bayesian parameter inference is performed with the QuickCBC algorithm of Cornish~\cite{Cornish:2021wxy} following the methodology established in our previous analysis of the O4a triggers~\cite{christensen:2026parameter}, to which we refer the reader for a detailed description. Briefly, the algorithm removes noise transients from the data using wavelets, the noise power spectral density is estimated on-source, and the posterior distribution is sampled with a parallel tempered Markov chain Monte Carlo algorithm~\cite{PhysRevLett.57.2607}. The waveforms are generated with the IMRPhenomD~\cite{Husa:2015iqa,Khan:2015jqa} model. The data from all the detectors contributing to a trigger are analyzed together. We report the estimates of the source frame masses $m_1$ and $m_2$, the detector frame chirp mass, $m_c$, the luminosity distance, $D_L$, the effective spin $\chi_{\textup{eff}} = (m_1\chi_{1z}+m_2\chi_{2z})/(m_1+m_2)$, the SNR in each interferometer, and the network SNR.

In contrast to the analysis of O4a data, where two sets of priors were used depending on the expected total mass of the binary, the priors are chosen individually for each trigger so that they enclose the chirp mass and the total mass parameters recovered by the search pipeline (Table~\ref{tab:table_triggers}).  For the trigger at 2024-04-22 21:35:13.42 UTC, the priors are: chirp mass $0.25 \, \textup{M}_\odot \le m_c \le 2.6 \, \textup{M}_\odot$ and total mass $1.0 \, \textup{M}_\odot \le m_t \le 7.0 \, \textup{M}_\odot$. The upper bound on the total mass is higher than in O4a in order to include the total mass of $6.13 \, \textup{M}_\odot$ recovered by the search pipeline. For the trigger at 2024-12-29 13:52:36.83 UTC, the priors are the same except for the total mass, $1.0 \, \textup{M}_\odot \le m_t \le 6.0 \, \textup{M}_\odot$. For the trigger at 2025-01-02 09:44:02.30 UTC, the reported chirp mass falls below our previous prior limits, so a lower mass range is used: $0.1 \, \textup{M}_\odot \le m_c \le 1.0 \, \textup{M}_\odot$ and $0.1 \, \textup{M}_\odot \le m_t \le 1.0 \, \textup{M}_\odot$. In all cases, the remaining priors are fixed as follows: the magnitude of the dimensionless spin of each component is $\chi_i \le 0.9$, the luminosity distance is $1 \, \textup{Mpc} \le D_L \le 1000 \, \textup{Mpc}$, $m_c$ is at most 0.435 times $m_t$, $m_2/m_1 \ge 0.05$, and the merger time has a width of 1 s. For the single detector analysis, the chirp mass prior is restricted to a narrow range around the value of the trigger, and the specific prior bounds with the corresponding results are detailed in Sec.~\ref{subsec:single-det-results}.

\section{Results}\label{sec:results}
The results of the parameter estimation are summarized in Tables~\ref{tab:table_PE} and \ref{tab:mc_and_chi}.

\begin{table*}
\caption{\label{tab:table_PE} {Parameter estimation results for the triggers for which the parameter estimation recovered posteriors are consistent with the search pipeline estimates. The primary and secondary masses are for the source frame. The SNR is given for each detector individually (H for LIGO Hanford, L for LIGO Livingston, and V for Virgo). The length of data used is noted.}}
\begin{ruledtabular}
\begin{tabular}{ccccccccc}
 Time& $m_{1}$ ($\textup{M}_\odot$)& $m_{2}$ ($\textup{M}_\odot$)&$D_L$ (Mpc)&H SNR
&L SNR&V SNR&Network SNR& Data length (s) \\  \hline
2024-12-29 13:52:36.83&$1.13^{+0.12}_{-0.16}$&$0.43^{+0.06}_{-0.03}$&$156.88^{+40.72}_{-47.62}$& 6.55&6.42&-&9.17&128 \\
2025-01-02 09:44:02.30&$0.30^{+0.03}_{-0.02}$&$0.24^{+0.02}_{-0.02}$&$30.90^{+8.98}_{-11.56}$&- &5.98&6.56&8.87&256
\end{tabular}
\end{ruledtabular}
\end{table*}

For the trigger at 2024-04-22 21:35:13.42 UTC the parameter estimation did not provide informative results, even after modifying the priors, the inference could not recover posteriors consistent with the estimates provided by the search pipeline. This trigger is discussed further in Sec.~\ref{sec:dq}. For the other two triggers, there is a good agreement between the recovered  detector frame mass components and chirp masses, and the estimates from the triggers. Both triggers, if real events, would correspond to compact binary systems with at least one sub-solar mass component. The trigger at 2024-12-29 13:52:36.83 UTC would have a primary component close to the sub-solar mass limit, and a secondary component of $m_2 \sim 0.43 \, \textup{M}_\odot$, while the trigger at 2025-01-02 09:44:02.30 UTC would have two sub-solar mass components.

\begin{figure}[tb]
    \centering
	\includegraphics[width=\columnwidth]{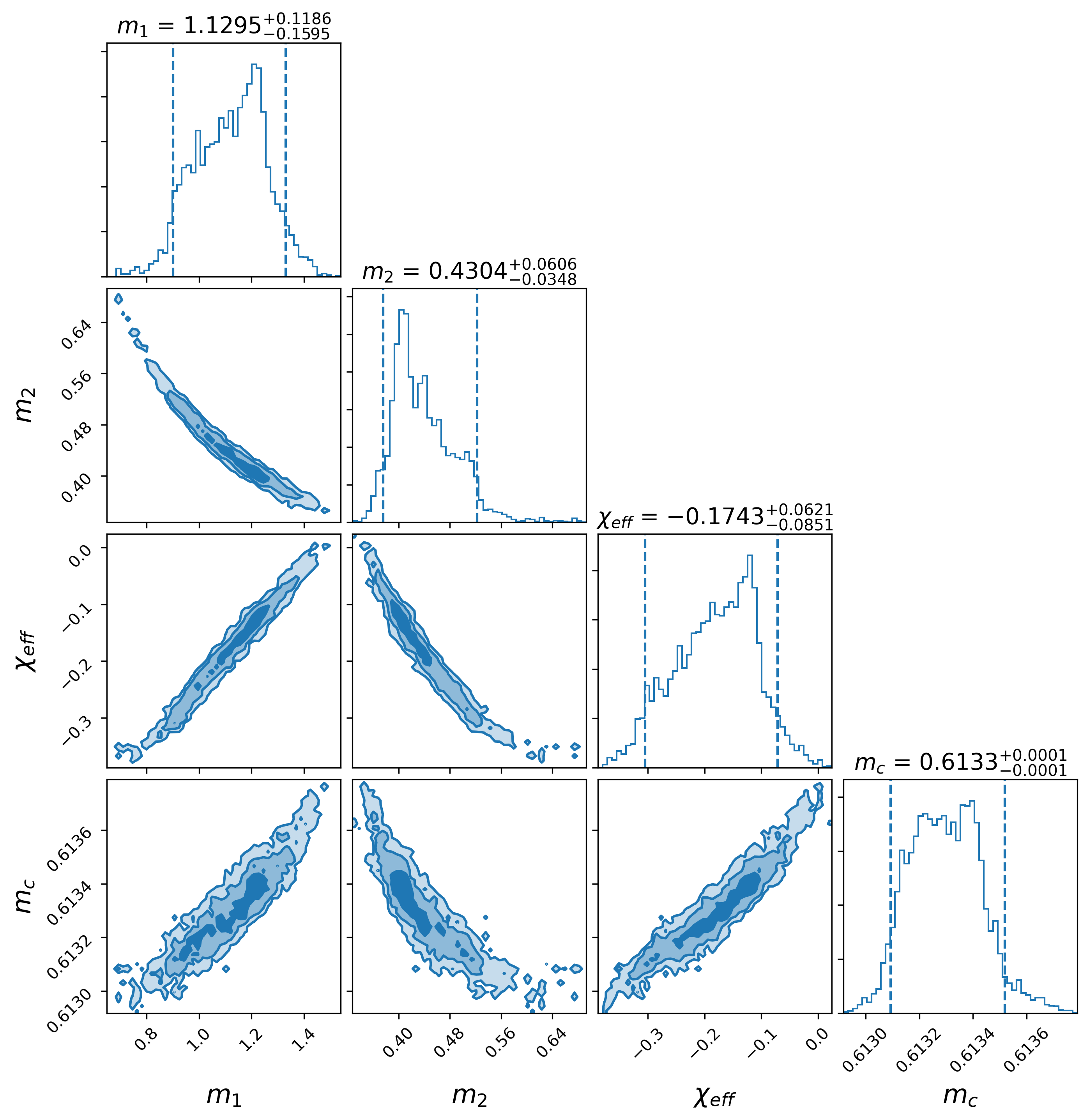}
	\caption{A corner plot for the trigger at 2024-12-29 13:52:36.83 UTC showing the source frame component masses, $m_1$ and $m_2$, the effective spin $\chi_{\rm eff}$, and the detector frame chirp mass $m_c$. The vertical dashed lines represent the $90\%$ credible interval.}
    \label{fig:1419515574_128_2}
\end{figure}

The trigger at 2024-12-29 13:52:36.83 UTC is estimated to be a binary with compact objects of  $m_1 \sim 1.13 \, \textup{M}_\odot$ and $m_2 \sim 0.43 \, \textup{M}_\odot$. Fig.~\ref{fig:1419515574_128_2} shows the joint posterior distributions for the source frame component masses, the detector frame chirp mass, and the effective spin. The mass estimates are consistent with the search pipeline values and indicate the presence of a sub-solar mass secondary object. Furthermore, because the lower bound of the $m_{1}$ credible interval extends down to $0.97 \, \textup{M}_\odot$, a sub-solar mass primary object is also not excluded.

\begin{figure}[tb]
    \centering
	\includegraphics[width=\columnwidth]{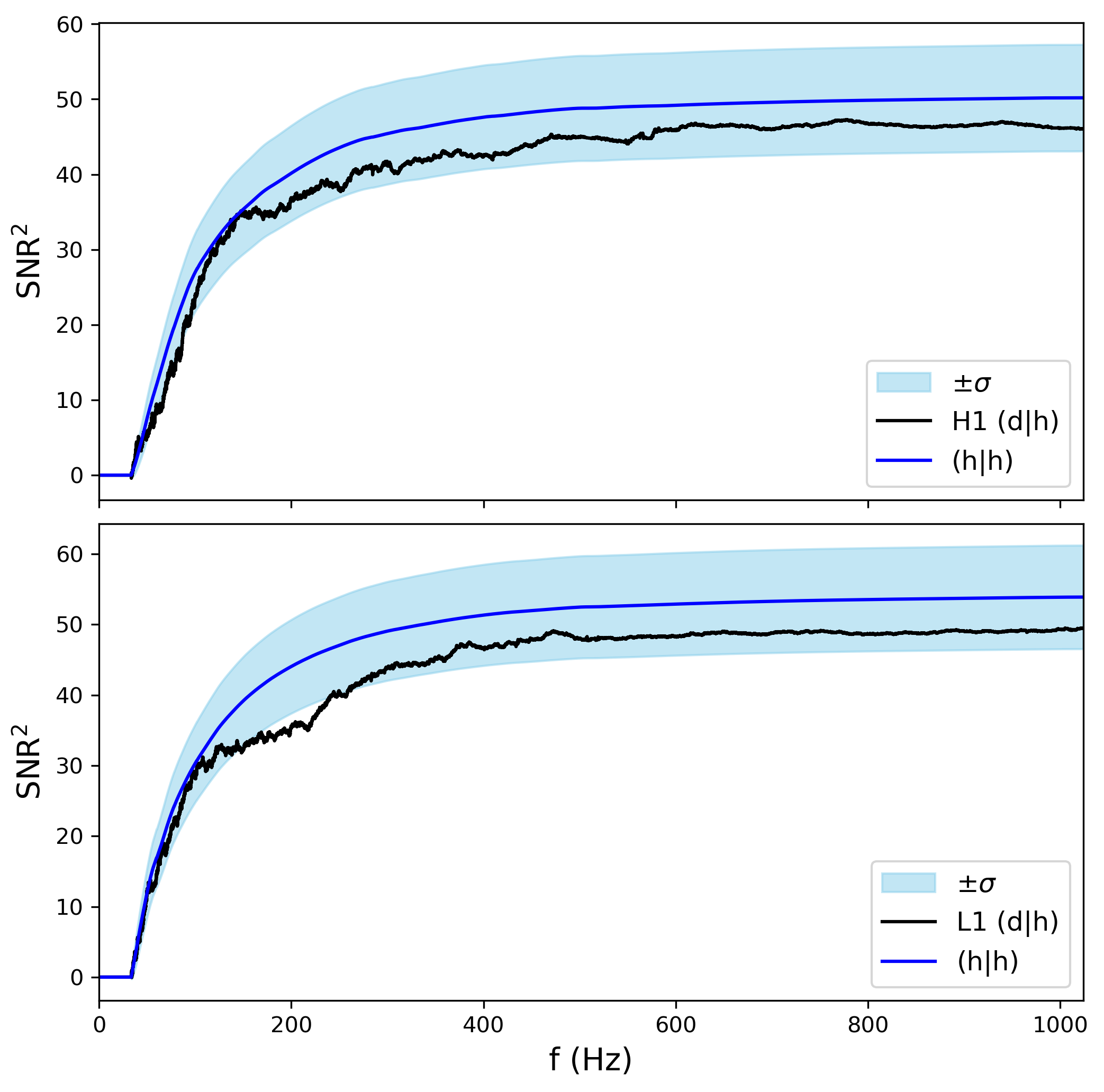}
	\caption{The SNR$^2$ of the signal as a function of frequency for the  2024-12-29 13:52:36.83 UTC trigger. The black line is calculated from the data ($d \mid h$). The blue line corresponds to a draw from the likelihood ($h \mid h$). The blue shaded region represents the $\pm 1 \sigma$ errors on the SNR$^2$ estimation.}
    \label{fig:1419515574_SNR2_H1L1_}
\end{figure}

We use the QuickCBC output to evaluate the single detector SNRs and the SNR$^2$ as a function of frequency. Fig.~\ref{fig:1419515574_SNR2_H1L1_} compares the measured SNR$^2(f)$ against the expected SNR$^2(f)$ drawn from the combined H-L likelihood. For this candidate, the accumulation of SNR$^2(f)$ across frequency is consistent with the theoretical expectation for a compact binary coalescence with the parameters given in Table~\ref{tab:table_PE}.

\begin{figure}[tb]
    \centering
	\includegraphics[width=\columnwidth]{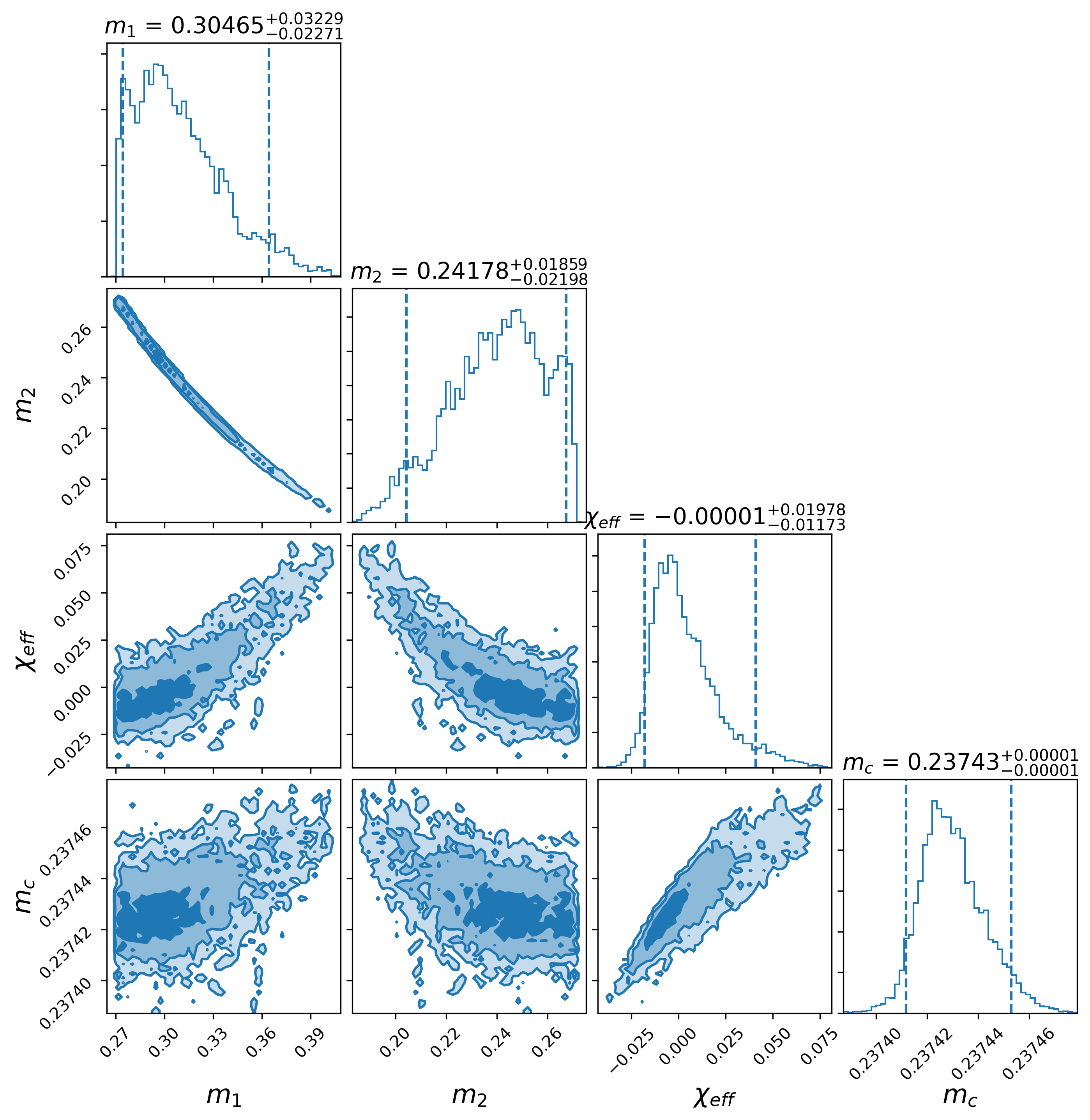}
	\caption{A corner plot for the trigger at 2025-01-02 09:44:02.30 UTC showing the source frame component masses, $m_1$ and $m_2$, the effective spin $\chi_{\rm eff}$, and the detector frame chirp mass $m_c$. The vertical dashed lines represent the $90\%$ credible interval.}
    \label{fig:1419846260_256_2}
\end{figure}

\begin{figure}[tb]
    \centering
	\includegraphics[width=\columnwidth]{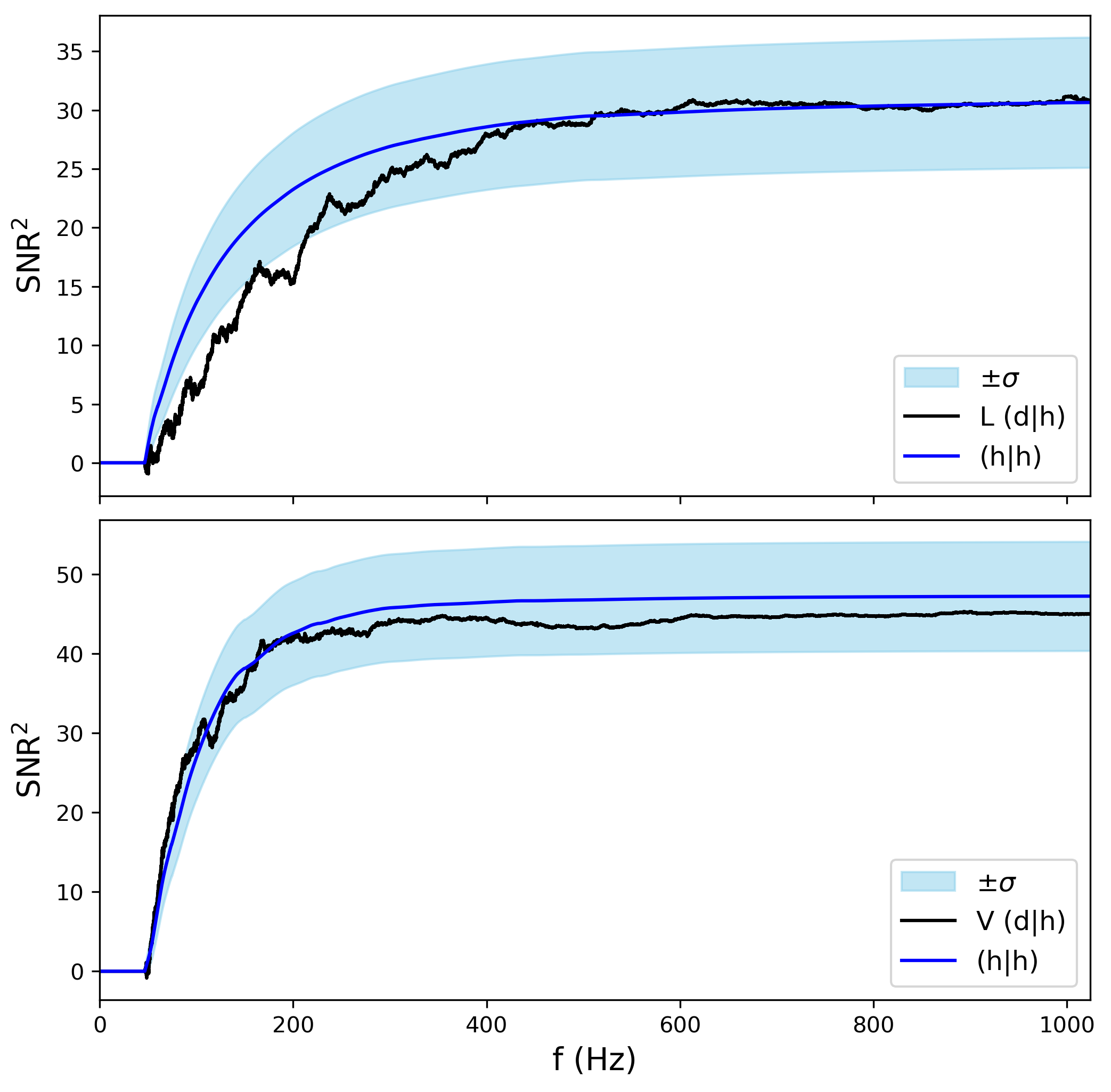}
	\caption{The SNR$^2$ of the signal as a function of frequency for the 2025-01-02 09:44:02.30 UTC trigger. The black line is calculated from the data ($d \mid h$). The blue line corresponds to a draw from the likelihood ($h \mid h$). The blue shaded region represents the $\pm 1 \sigma$ errors on the SNR$^2$ estimation.}
    \label{fig:1419846260_SNR2_L1V1}
\end{figure}

The trigger at 2025-01-02 09:44:02.30 UTC is estimated to be a binary with compact objects of  $m_1 \sim 0.30 \, \textup{M}_\odot$ and $m_2 \sim 0.24 \, \textup{M}_\odot$. Fig.~\ref{fig:1419846260_256_2} shows the joint posterior distributions for the source frame component masses, the detector frame chirp mass, and the effective spin. The mass estimates are consistent with the search pipeline values and indicate the presence of a sub-solar mass object, with both components below $1 \, \textup{M}_\odot$. In Fig.~\ref{fig:1419846260_SNR2_L1V1}, the SNR$^2(f)$ accumulation is consistent with the theoretical expectation for a compact binary coalescence with parameters given in Table~\ref{tab:table_PE}. In this case the SNR$^2(f)$ is calculated from the combined L-V data. 


The spin estimates from the parameter inference are similarly consistent with the search pipeline values. The LVK reports the dimensionless spin components projected along the orbital axis $\chi_{1z}$ and $\chi_{2z}$, of the highest ranked template for each trigger. From these values, we calculate the trigger's effective spin $\chi_{\rm eff}$ which depends solely on the mass ratio and can thus be evaluated using the recovered detector frame masses. Table~\ref{tab:mc_and_chi} shows that the trigger values for both $m_{c}$ and $\chi_{\rm eff}$ are consistent with the posterior obtained from parameter estimation.

\begin{table*}
\caption{\label{tab:mc_and_chi} Comparison of the spins and detector frame chirp masses as given by the trigger, given in Table~\ref{tab:table_triggers}, and the parameter estimation (PE) for the event for which the parameter estimation recovered posteriors are consistent with the search pipeline estimates.}
\begin{ruledtabular}
\begin{tabular}{ccccc}
 Time& $m_{c}$ ($\textup{M}_\odot$) trigger& $m_{c}$ ($\textup{M}_\odot$) PE&$\chi_{\textup{eff}}$ trigger&$\chi_{\textup{eff}}$ PE \\  \hline
2024-12-29 13:52:36.83&0.613&$0.6133^{+0.0001}_{-0.0001}$&-0.212&$-0.1743^{+0.0621}_{-0.0851}$ \\
2025-01-02 09:44:02.30&0.236&$0.23743^{+0.00001}_{-0.00001}$&0.003&$-0.00001^{+0.01978}_{-0.01173}$ 
\end{tabular}
\end{ruledtabular}
\end{table*}

\subsection{Analysis of single detector data}
\label{subsec:single-det-results}

Following the approach used in the O4a analysis~\cite{christensen:2026parameter}, the consistency of the combined results is tested by analyzing the data from each detector separately, and by looking for a similar parameter estimation mode in the posterior distribution of the detector frame masses. Since the single detector SNR is lower than that of the network, the chirp mass prior is restricted to a narrow range around the recovered chirp mass of the trigger. This test is applied to the two triggers for which the combined analysis gave informative results. 

\begin{figure}[tb]
    \centering
	\includegraphics[width=\columnwidth]{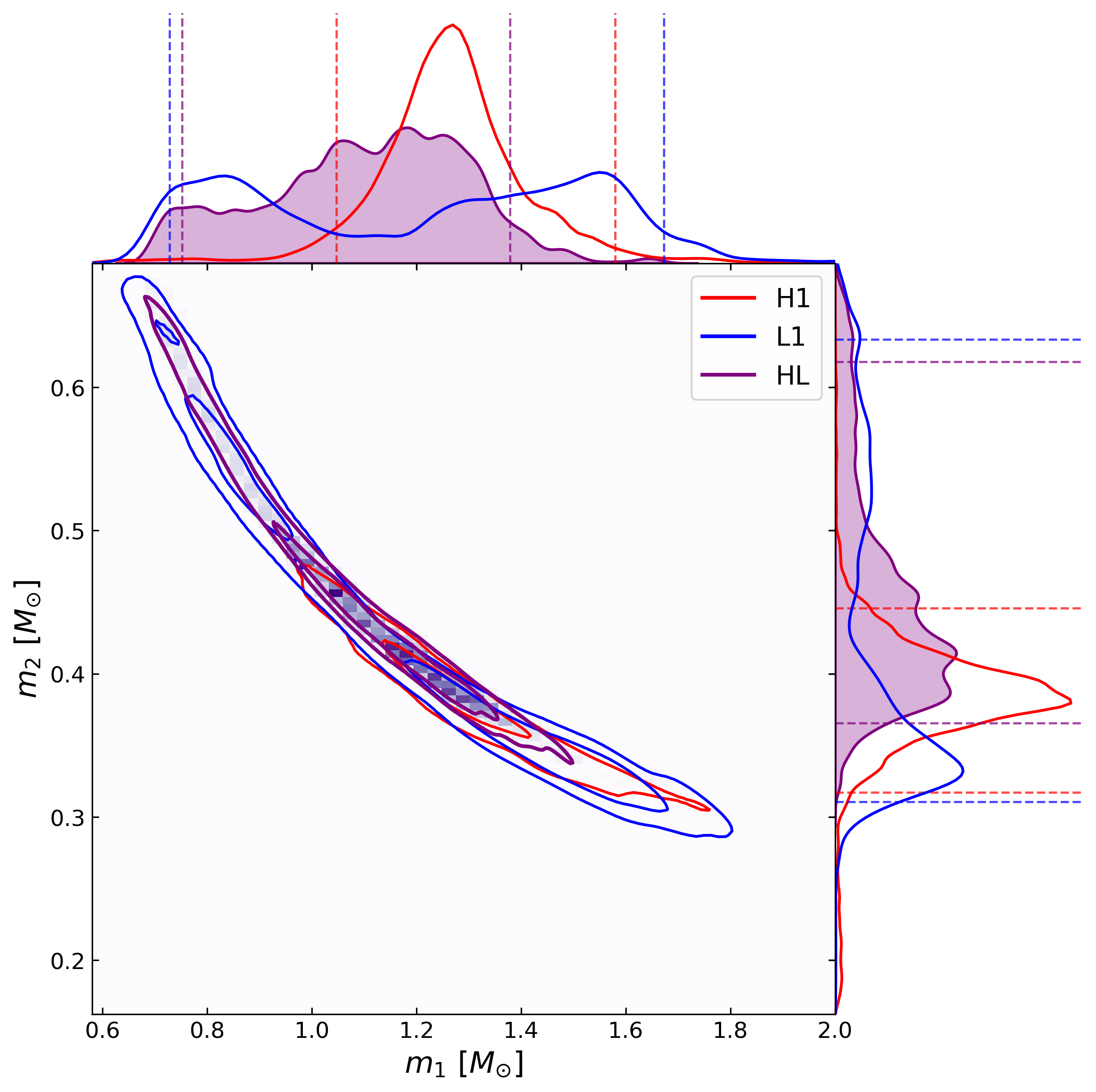}
	\caption{Posterior distributions for the detector frame component masses, $m_1$ and $m_2$, for the trigger at 2024-12-29 13:52:36.83 UTC. The estimates come from analyzing only the data from H, only from L, and analyzing H and L together. The vertical dashed lines represent the $90\%$ credible interval for each analysis..}
    \label{fig:1419515574_128_1s}
\end{figure}

\begin{figure}[tb]
    \centering
	\includegraphics[width=\columnwidth]{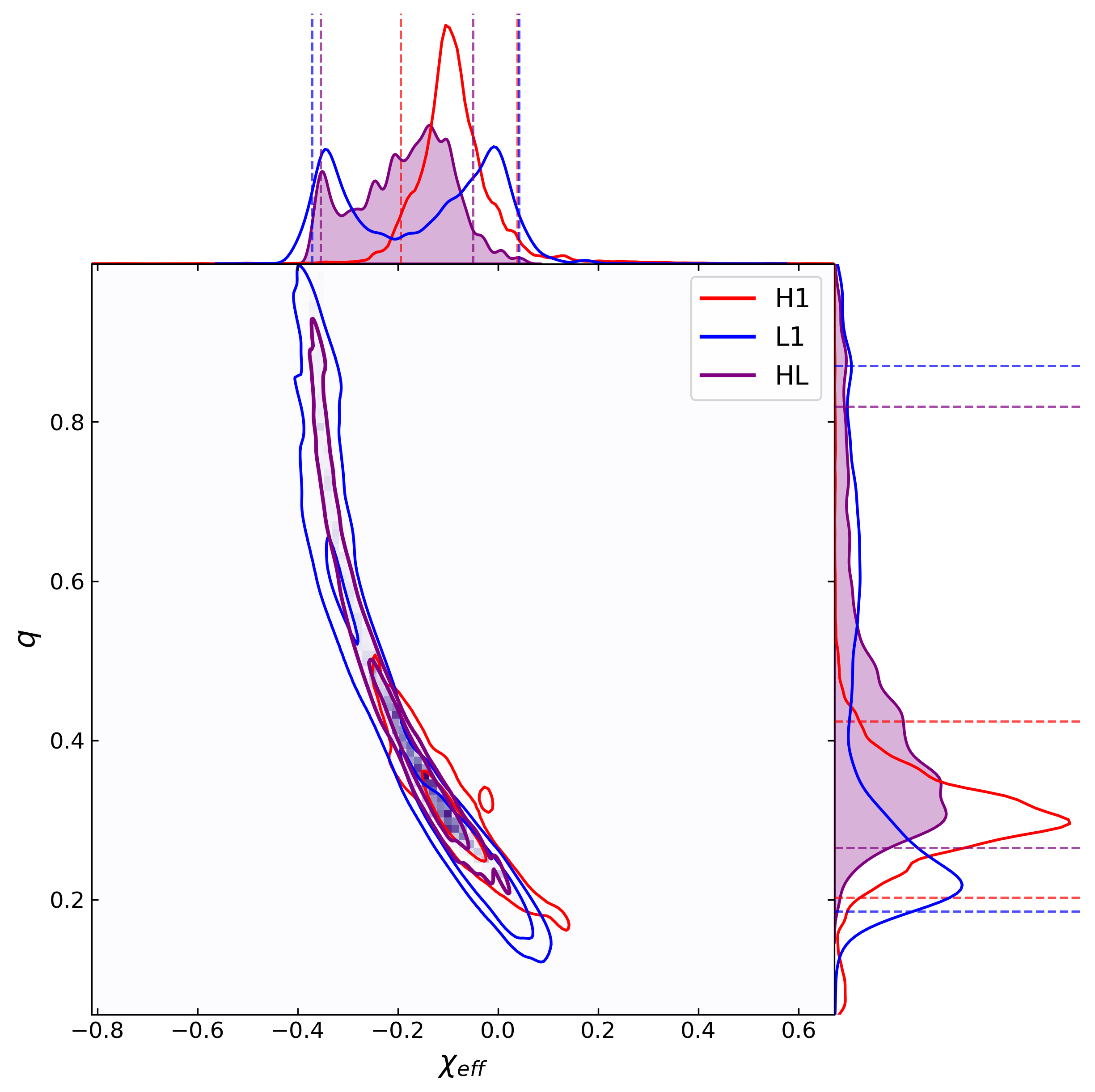}
	\caption{Posterior distributions for the effective spin $\chi_{\rm eff}$ and the mass ratio $q=m_2/m_1$ for the trigger at 2024-12-29 13:52:36.83 UTC. The estimates come from analyzing only the data from H, only from L, and analyzing H and L together. The vertical dashed lines represent the $90\%$ credible interval for each analysis.}
    \label{fig:chi-q-1419515574_128_1s}
\end{figure}

For the trigger at 2024-12-29 13:52:36.83 UTC, the H and L data are analyzed separately with a chirp mass prior of $0.59 ~ \textup{M}_\odot < m_c < 0.63 ~ \textup{M}_\odot$. The parameter estimation results are given in Table~\ref{tab:LIGO_1D}, and Fig.~\ref{fig:1419515574_128_1s}. In both detectors the chirp mass is recovered as $0.613 ~ \textup{M}_\odot$, which coincides with the value of the trigger and with the combined parameter estimation analysis. The component masses obtained from the H and L data are in agreement with those of the combined parameter estimation analysis, although with broader posteriors and favoring a slightly larger primary mass and smaller secondary mass. The effective spin and the luminosity distance from the combined analysis are in agreement with the individual analyses. The joint distribution of $\chi_{\rm eff}$ and the mass ratio $q = m_2/m_1$ is shown in Fig.~\ref{fig:chi-q-1419515574_128_1s}.

\begin{table*}
\caption{\label{tab:LIGO_1D} Individual parameter estimation results for the trigger at 2024-12-29 13:52:36.83 UTC showing the detector frame chirp mass $m_c$, the component masses $m_1$ and $m_2$, the effective spin $\chi_{\rm eff}$, luminosity distance $D_{L}$, SNR, and the data length.}
\begin{ruledtabular}
\begin{tabular}{cccccccc}
 Detector& $m_{c}$ ($\textup{M}_\odot$)& $m_{1}$ ($\textup{M}_\odot$)&$m_{2}$ ($\textup{M}_\odot$)&$\chi_{\textup{eff}}$&$D_L$ (Mpc)&SNR&Data length (s) \\  \hline
H&$0.613^{+0.001}_{-0.001}$&$1.27^{+0.13}_{-0.11}$&$0.39^{+0.03}_{-0.03}$&$-0.09^{+0.07}_{-0.06}$&$192.50^{+62.43}_{-38.24}$ &6.30 & 128\\
L&$0.613^{+0.001}_{-0.001}$&$1.27^{+0.29}_{-0.46}$&$0.38^{+0.18}_{-0.05}$&$-0.11^{+0.12}_{-0.23}$&$193.60^{+58.99}_{-46.75}$ & 6.36&128
\end{tabular}
\end{ruledtabular}
\end{table*}

\begin{figure}[tb]
    \centering
	\includegraphics[width=\columnwidth]{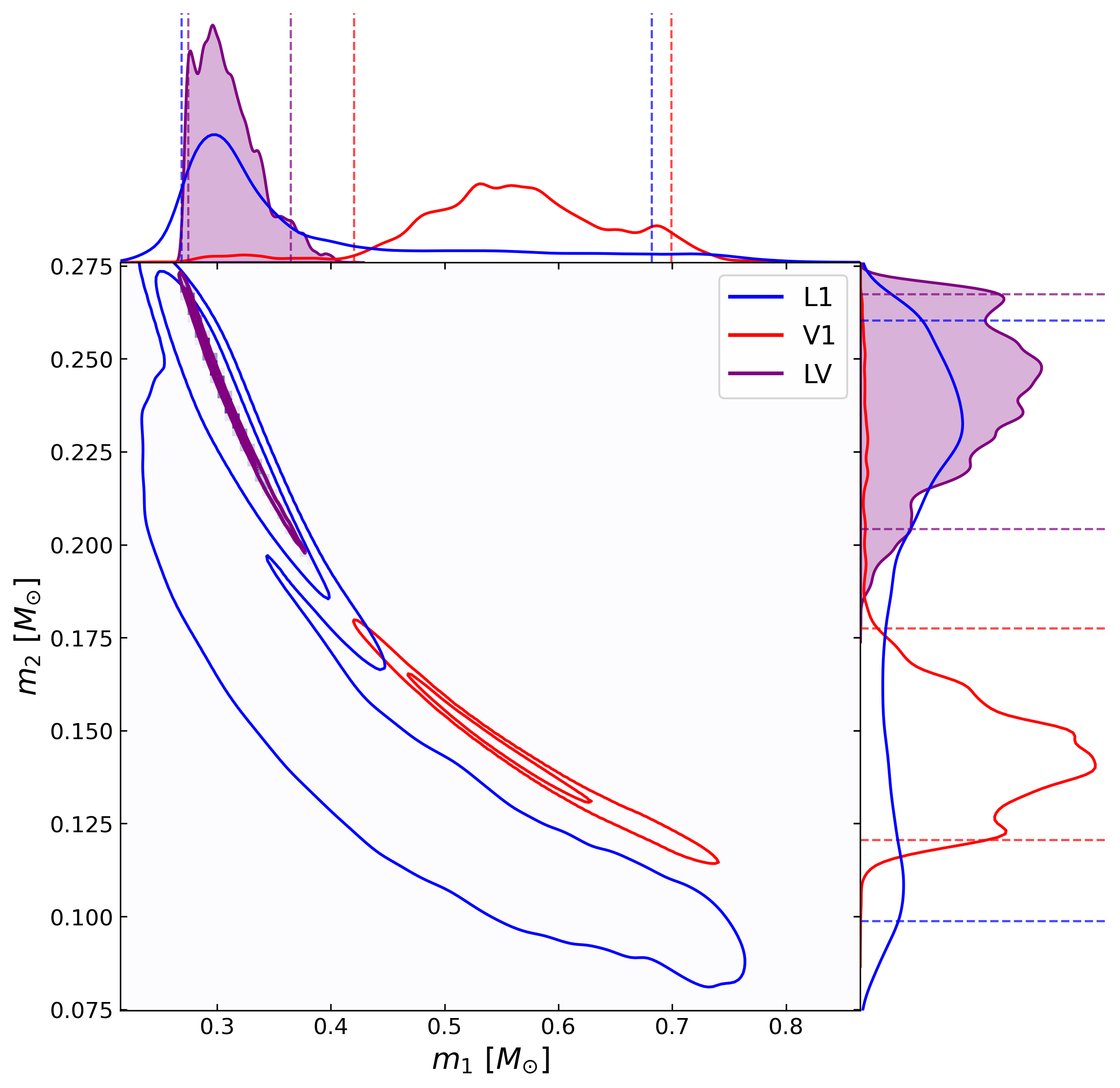}
	\caption{Posterior distributions for the detector frame component masses, $m_1$ and $m_2$, for the trigger at 2025-01-02 09:44:02.30 UTC. The estimates come from analyzing only the data from L, only from V, and analyzing L and V together. The vertical dashed lines represent the $90\%$ credible interval for each analysis.}
    \label{fig:1419846260_256_1s}
\end{figure}

\begin{figure}[tb]
    \centering
	\includegraphics[width=\columnwidth]{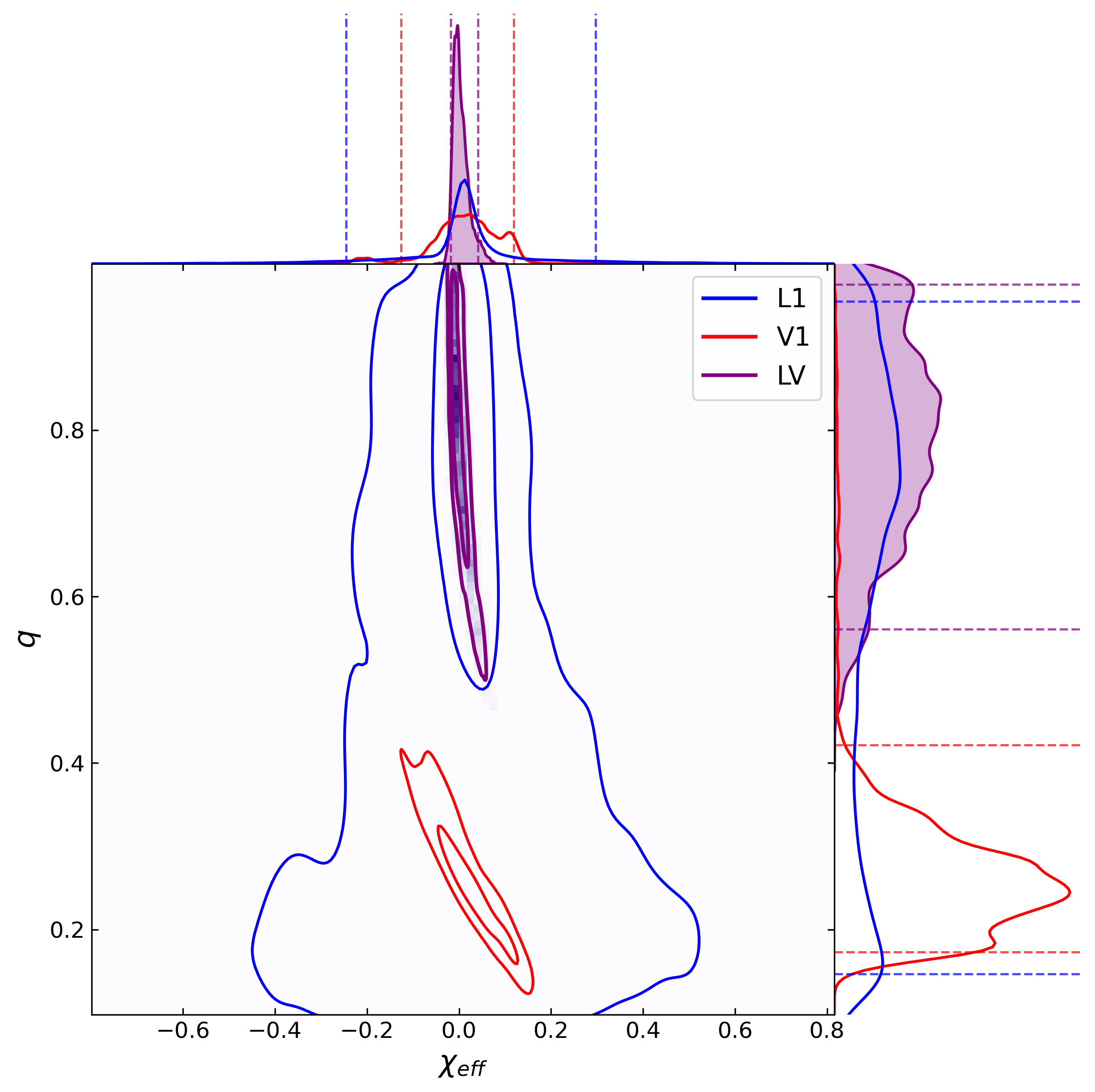}
	\caption{Posterior distributions for the effective spin $\chi_{\rm eff}$ and the mass ratio $q=m_2/m_1$ for the trigger at 2025-01-02 09:44:02.30 UTC. The estimates come from analyzing only the data from L, only from V, and analyzing L and V together. The vertical dashed lines represent the $90\%$ credible interval for each analysis.}
    \label{fig:chi-q-1419846260_256_1s}
\end{figure}

For the trigger at 2025-01-02 09:44:02.30 UTC, the L and V data are analyzed separately with a chirp mass prior of $0.22 ~ \textup{M}_\odot < m_c < 0.26 ~ \textup{M}_\odot$. The parameter estimation results are given in Table~\ref{tab:LIGO_1D2}, Fig.~\ref{fig:1419846260_256_1s}, and Fig.~\ref{fig:chi-q-1419846260_256_1s}. The chirp mass is recovered consistently in both detectors. The L analysis gives component masses and an effective spin that are close to those of the combined L-V analysis with broader posteriors, as expected for a SNR of $5.25$. In contrast, the V analysis gives a larger primary mass $m_1 = 0.56^{+0.09}_{-0.08} ~ \textup{M}_\odot$, and a smaller secondary mass, $m_2 = 0.14^{+0.02}_{-0.02} ~ \textup{M}_\odot$, than the combined analysis, which corresponds to a more asymmetric binary. The difference between the V posteriors and the combined posteriors is larger than the quoted uncertainties, and is taken into account in the assessment of this trigger.

\begin{table*}
\caption{\label{tab:LIGO_1D2} Individual parameter estimation results for the trigger at 2025-01-02 09:44:02.30 UTC showing the detector frame chirp mass $m_c$, the component masses $m_1$ and $m_2$, the effective spin $\chi_{\rm eff}$, luminosity distance $D_{L}$, SNR, and the data length.}
\begin{ruledtabular}
\begin{tabular}{cccccccc}
 Detector& $m_{c}$ ($\textup{M}_\odot$)& $m_{1}$ ($\textup{M}_\odot$)&$m_{2}$ ($\textup{M}_\odot$)&$\chi_{\textup{eff}}$&$D_L$ (Mpc)&SNR&Data length (s) \\  \hline
L&$0.24^{+0.001}_{-0.001}$&$0.32^{+0.20}_{-0.04}$&$0.22^{+0.03}_{-0.09}$&$0.01^{+0.07}_{-0.07}$&$122.48^{+741.47}_{-54.01}$ &5.25 & 256\\
V&$0.24^{+0.001}_{-0.001}$&$0.56^{+0.09}_{-0.08}$&$0.14^{+0.02}_{-0.02}$&$0.02^{+0.07}_{-0.06}$&$23.97^{+7.19}_{-6.12}$ & 6.94&256
\end{tabular}
\end{ruledtabular}
\end{table*}

\section{Signal injection study}\label{sec:inj}

\begin{figure*}[tb]
    \centering
    \includegraphics[width=\linewidth]{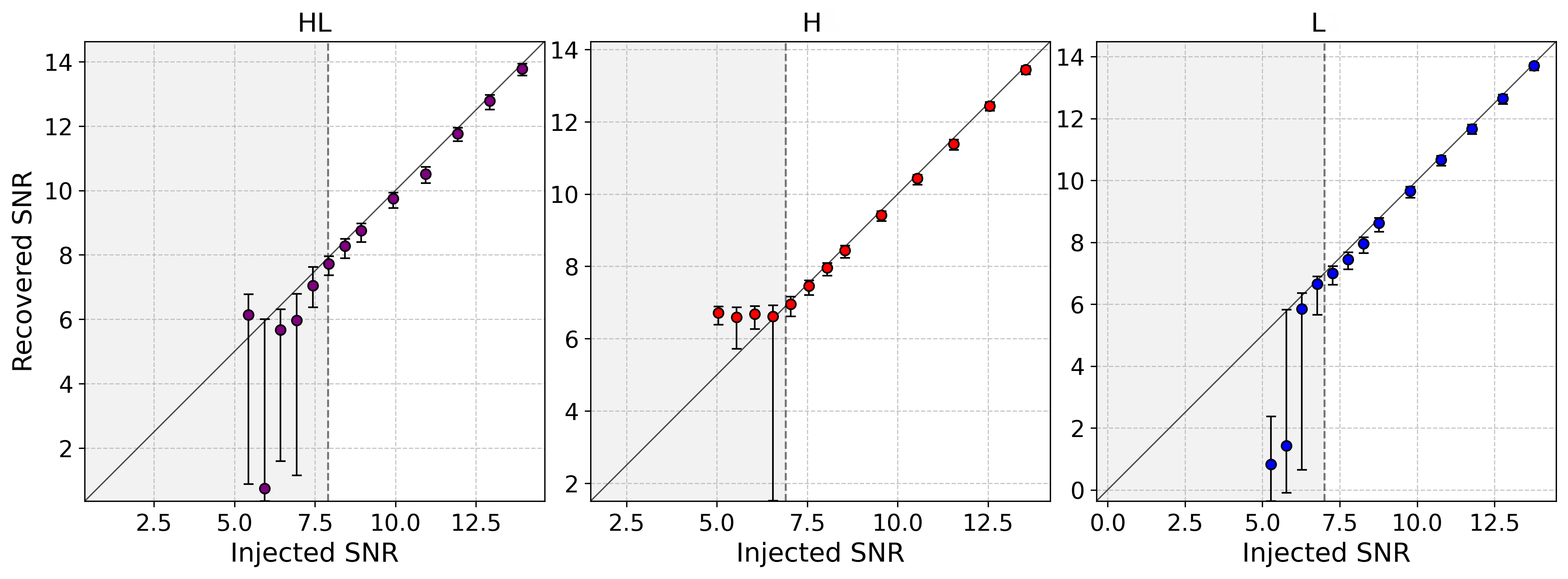}
	\caption{Recovered SNR as a function of the injected SNR for the combined network of detectors, and for each individual detector. The solid diagonal line indicates the ideal case of perfect recovery. The vertical dashed lines and gray shaded areas indicate the approximate threshold value below which the parameter estimation no longer accurately recovers the injected signal. Injections use the parameters of the 2024-12-29 13:52:36.83 UTC trigger.}
    \label{fig:injectionSNR}
\end{figure*}

A signal injection study is performed to determine the SNR above which the parameters of a low mass binary can be recovered properly. The injected signal mimics the parameters of the trigger at 2024-12-29 13:52:36.83 UTC: $m_1 = 1.04 ~ \textup{M}_\odot$, $m_2 = 0.49 ~ \textup{M}_\odot$, $\chi_{1z} = -0.33$, and $\chi_{2z} = 0.040$. The signal is injected into the H and L data with its merger time shifted by 1000 s with respect to the trigger. This time shift preserves the local noise characteristics while avoiding overlap with the original trigger. The SNR of the injection is varied, and each injection is analyzed with the same QuickCBC configuration as the trigger.  Fig.~\ref{fig:injectionSNR} shows the recovered SNR as a function of the injected SNR for the combined HL data and for H and L individually.

In the combined analysis, the injected parameters are recovered accurately above a network SNR of $\sim 7.8$. For the single detector analysis, the corresponding thresholds are $\sim 6.9$ for H and $\sim 7.0$ for L. Below these values, the recovered SNR deviates from the injected value with large uncertainties in all the recovered parameters. Above the thresholds, the recovered SNR follows the injected value, and the injected parameters lie within the recovered posterior distributions. These thresholds are comparable to those of the O4a injection study, where a network SNR of $\sim 8.2$ and single detector SNRs of $\sim 7$ and $\sim 8.5$ were required~\cite{christensen:2026parameter}. The network SNR of the trigger at 2024-12-29 13:52:36.83 UTC found by the Bayesian inference analysis is $\sim 9.17$, which lies above the network threshold given by the injection study.

Because our injection study passes signals directly to QuickCBC without imposing a search pipeline false alarm rate selection cut, it characterizes intrinsic parameter recovery behavior as a function of SNR rather than search selected populations, where false alarm rate thresholding can bias recovered SNRs and masses near detection limits. Examining the published LVK O4b sub-solar mass injection and pipeline results~\cite{lvk_ssm_o4b_injections_2026} can further clarify how FAR selection shapes the detectable sub-solar mass population and complement our single parameter set SNR threshold study.

\section{Data Quality Checks}\label{sec:dq}

Parameter estimation assumes that the instrument noise is stationary and Gaussian. The search pipelines are robust against certain types of non-stationarity and non-Gaussianity, and QuickCBC removes noise transients using wavelet denoising, but the likelihood still assumes wide sense stationary noise after glitch subtraction. This assumption may not hold over the long stretches of data required for the analysis of low mass binaries. The data quality of the data strain is therefore analyzed with the diagnostics of~\cite{christensen:2026parameter}, which are summarized below. 

The strain data is whitened and the spectral lines are subtracted using BayesWave~\cite{Cornish_2015,PhysRevD.91.084034,Cornish:2020dwh, PhysRevD.109.064040}. The data of all the detectors, including V, are processed in the same way. The whitened data are transformed with the  Wilson-Daubechies-Meyer (WDM) wavelet transform using pixels of bandwidth $\Delta F = 4$ Hz and duration $\Delta T = 0.125$ s, and the transform is normalized so the pixels follow a $N(0,1)$ distribution for Gaussian noise. From these normalized wavelet pixels, three data quality diagnostics are computed. The first diagnostic is the frequency averaged wavelet power as a function of time. For stationary noise, this quantity has a mean of 1 and a variance of $1/N_f$, where $N_f$ is the number of frequency pixels summed at each time step. The second is a time frequency map of power fluctuations, obtained by smoothing the pixel power with a Gaussian window of widths $\sigma_f = 3\Delta F$ and $\sigma_t = 3\Delta T$ and subtracting the expected mean of unity to highlight localized departures from stationarity. The third applies the Anderson-Darling test to $n_f \times n_t$ blocks of pixels, using the variant that assumes a known mean and variance to identify both localized excesses in power and deviations from a normal distribution. The resulting statistics are converted into a $p$-value for the hypothesis that the pixels are $N(0,1)$ distributed, and the distribution of the $p$-value is compared with the expected 1-2-3$\sigma$ sample variation.

The diagnostics are applied to the data of every detector used in the analysis of each trigger over the same stretches of data as the one used in the parameter estimation analysis. The trigger at 2024-12-29 13:52:36.83 UTC, analyzed with H and L data over 128s, serves as an example of good data quality. For the trigger at 2024-04-22 21:35:13.42 UTC, the 256s of H and L data are analyzed to understand the discrepancy between the parameter estimation results and the parameters of the search pipeline template. Finally, for the trigger at 2025-01-02 09:44:02.30 UTC, the 256s segments of L and V data are analyzed to understand the inconsistency between the results of the combined and those of the single detector analysis. 

\begin{figure}[tb]
    \centering
	\includegraphics[width=\columnwidth]{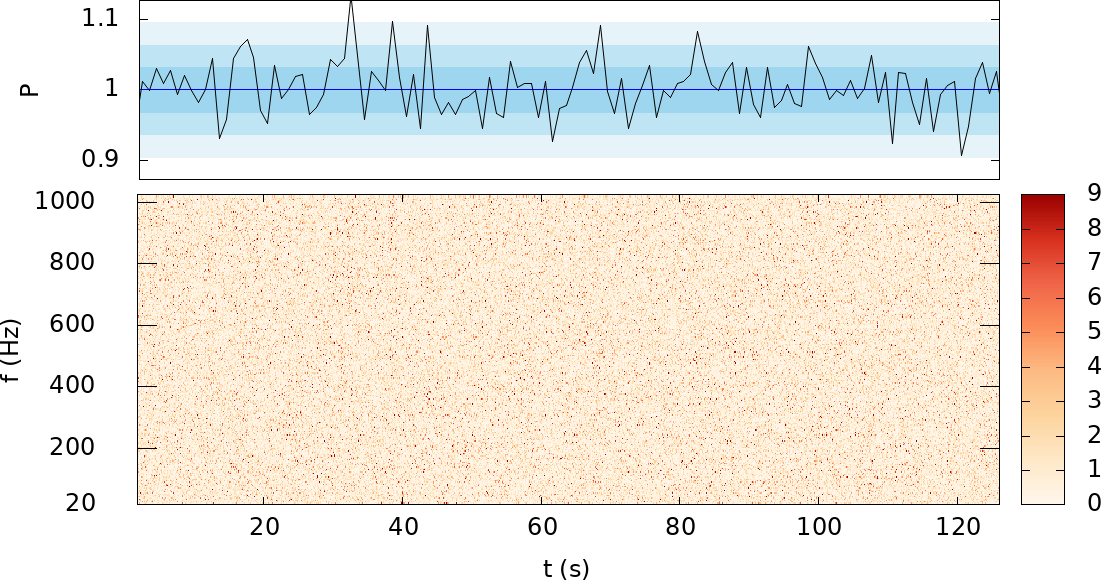}
	\caption{The WDM power distribution for whitened data from the L detector for the trigger from 2024-12-29 13:52:36.83 UTC (1419515574.83 GPS). The data covers the 128 seconds from GPS time 1419515450 to 1419515578. The power level stays within the expected range, indicating that the data are stationary during this period.}
    \label{fig:power_1419515574_1}
\end{figure}

\begin{figure}[tb]
    \centering
	\includegraphics[width=\columnwidth]{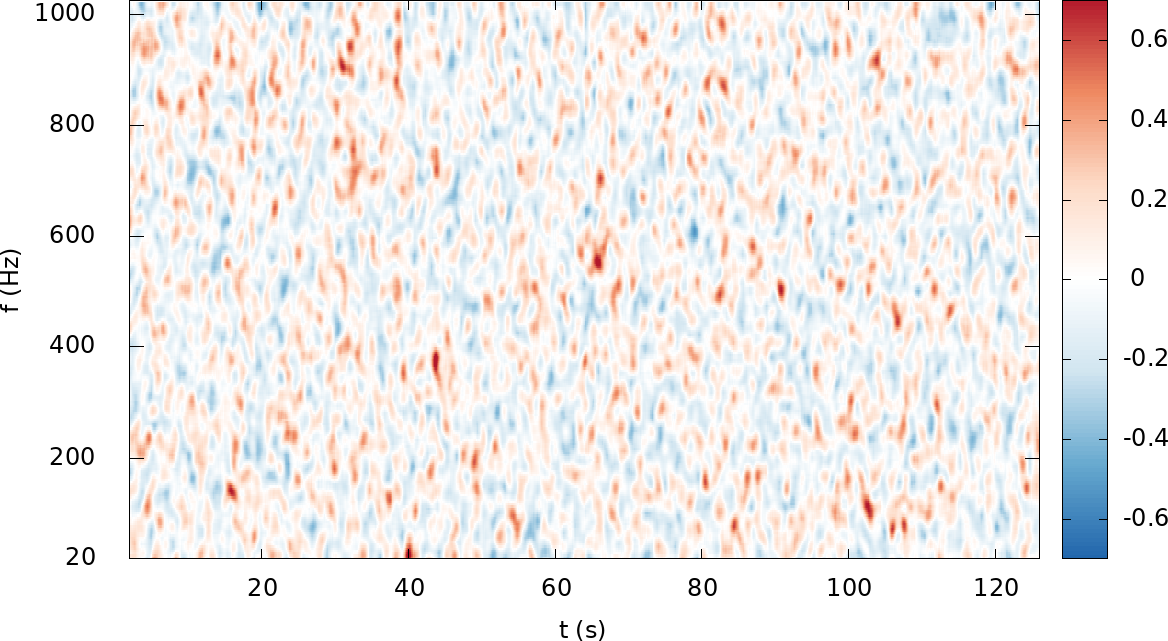}
	\caption{The smoothed WDM power fluctuation map for the same stretch of data shown in Fig.~\ref{fig:power_1419515574_1}.}
    \label{fig:tranPS_1419515574_1}
\end{figure}

\begin{figure}[tb]
    \centering
	\includegraphics[width=\columnwidth]{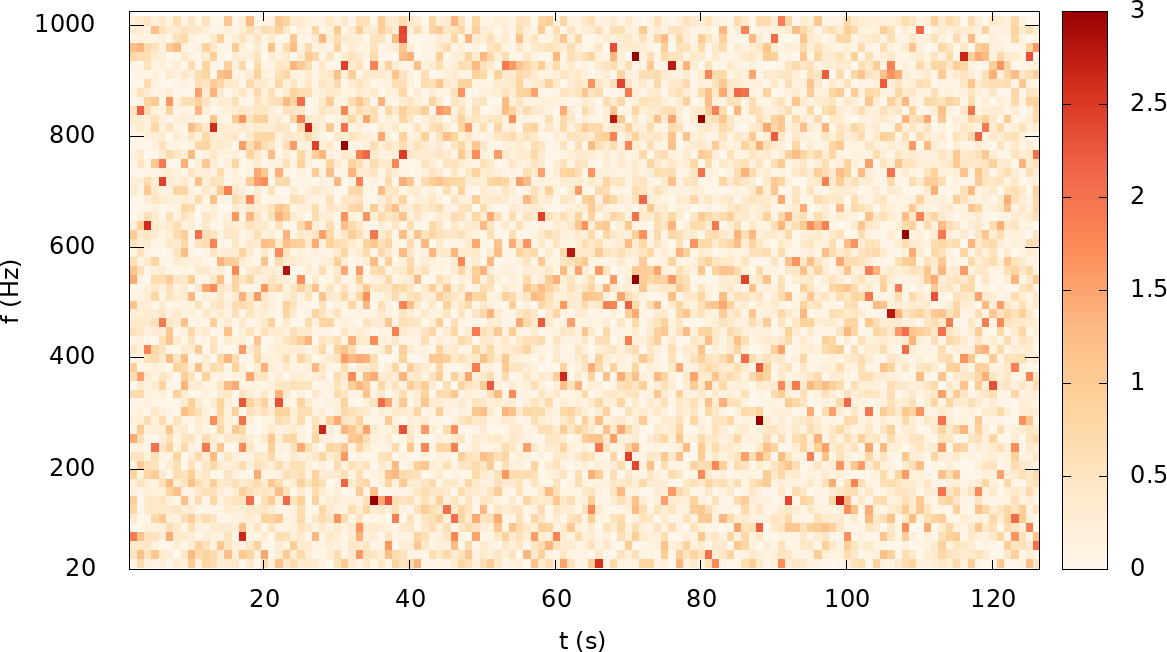}
	\caption{Anderson-Darling $p$-values for the same stretch of data shown in Fig.~\ref{fig:power_1419515574_1}. The color scale shows $-\log_{10}(p)$. }
    \label{fig:pvalues_1419515574_1}
\end{figure}

\begin{figure}[tb]
    \centering
	\includegraphics[width=\columnwidth]{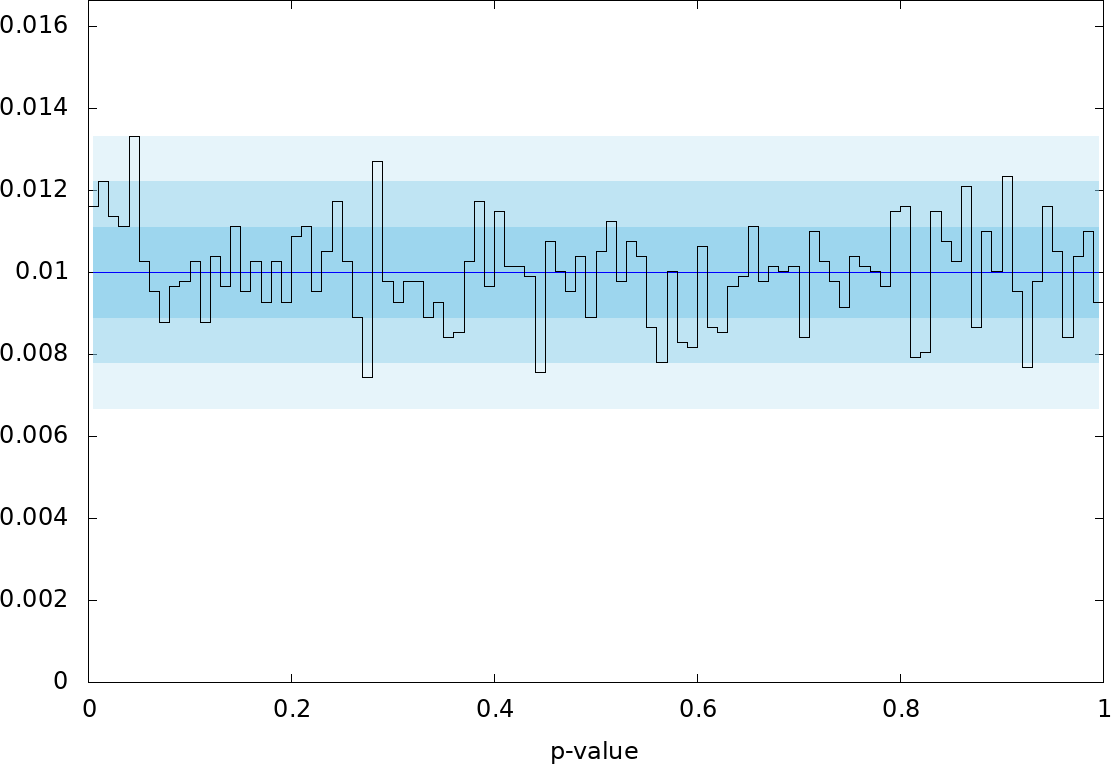}
	\caption{Anderson-Darling p-value histogram for the same stretch of data shown in Fig.~\ref{fig:power_1419515574_1}.}
    \label{fig:phist_1419515574_1}
\end{figure}

The diagnostics using the data from L for the trigger at 2024-12-29 13:52:36.83 UTC are shown in Figs.~\ref{fig:power_1419515574_1}--\ref{fig:phist_1419515574_1}, with the corresponding H plots showing a similar behaviour. For both H and L, the frequency averaged power remains within the expected range, the smoothed fluctuation maps exhibit no localized departures from stationarity, and the Anderson-Darling $p$-values follow the expected distribution. The data around the trigger is therefore consistent with stationary, Gaussian noise and works as a reference of clean data for the other two triggers.

\begin{figure}[tb]
    \centering
	\includegraphics[width=\columnwidth]{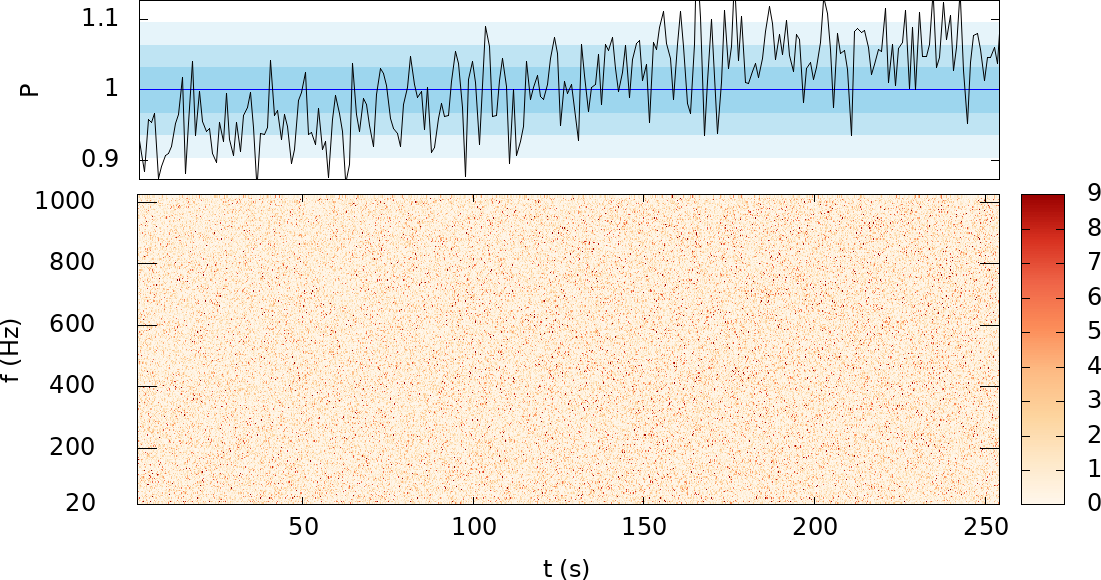}
	\includegraphics[width=\columnwidth]{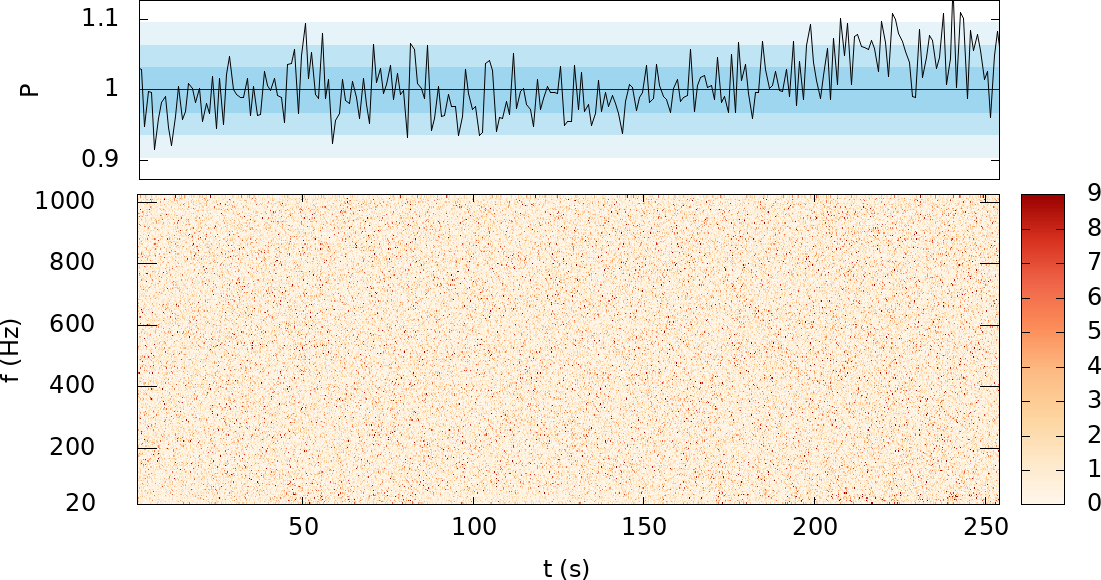}
	\caption{ The WDM power distribution for whitened data from the H (above) and L (below) for the trigger from 2024-04-22 21:35:13.42 UTC (1397856931.42 GPS). The data shows non-stationary lines alongside power excess in H and power excess near the merger time in L.}
    \label{fig:bad-data1}
\end{figure}

\begin{figure}[tb]
    \centering
	\includegraphics[width=\columnwidth]{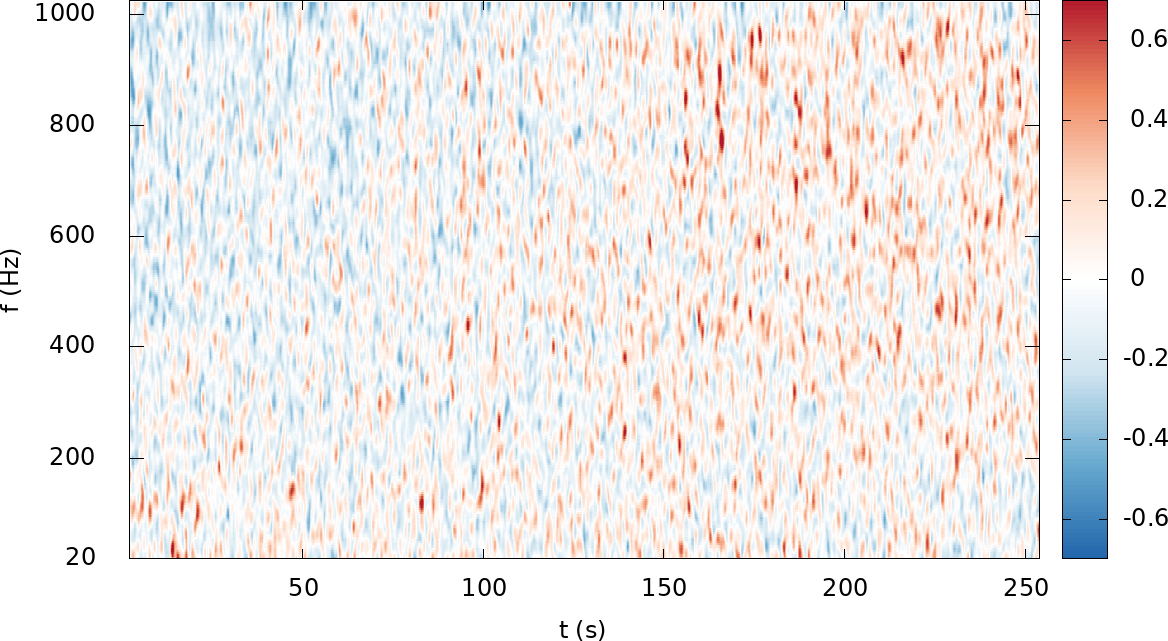}
	\includegraphics[width=\columnwidth]{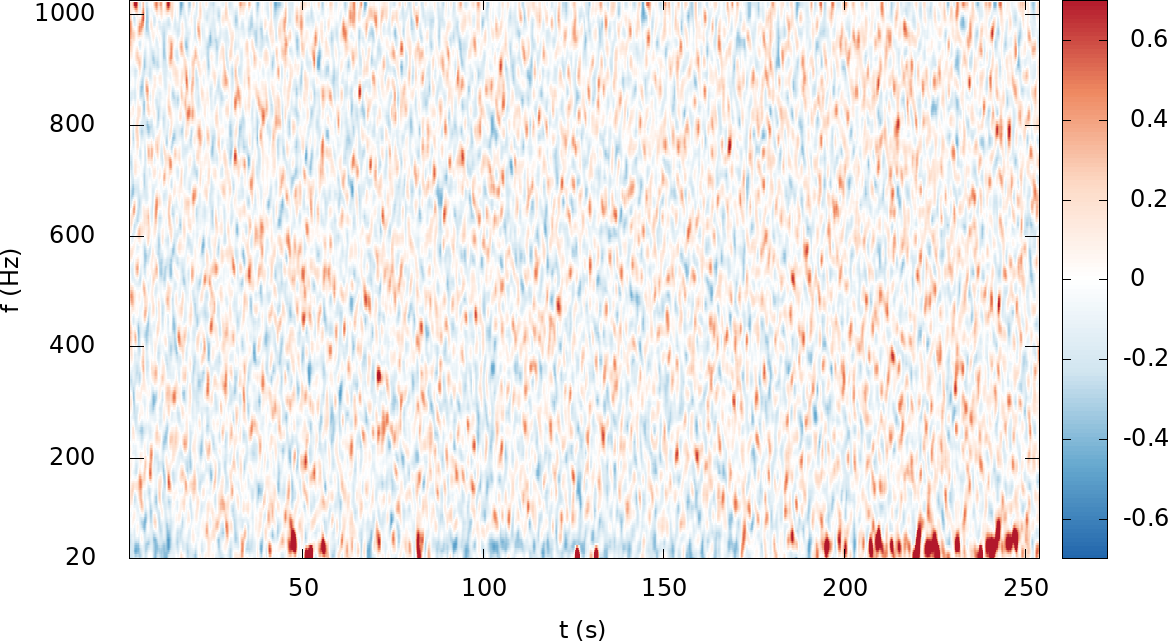}
	\caption{The smoothed WDM power fluctuation map for whitened data from the H (above) and L (below) for the trigger from 2024-04-22 21:35:13.42 UTC (1397856931.42 GPS). The data shows non-stationary lines in H and low frequency glitching near the merger time in L.}
    \label{fig:bad-data2}
\end{figure}

\begin{figure}[tb]
    \centering
	\includegraphics[width=\columnwidth]{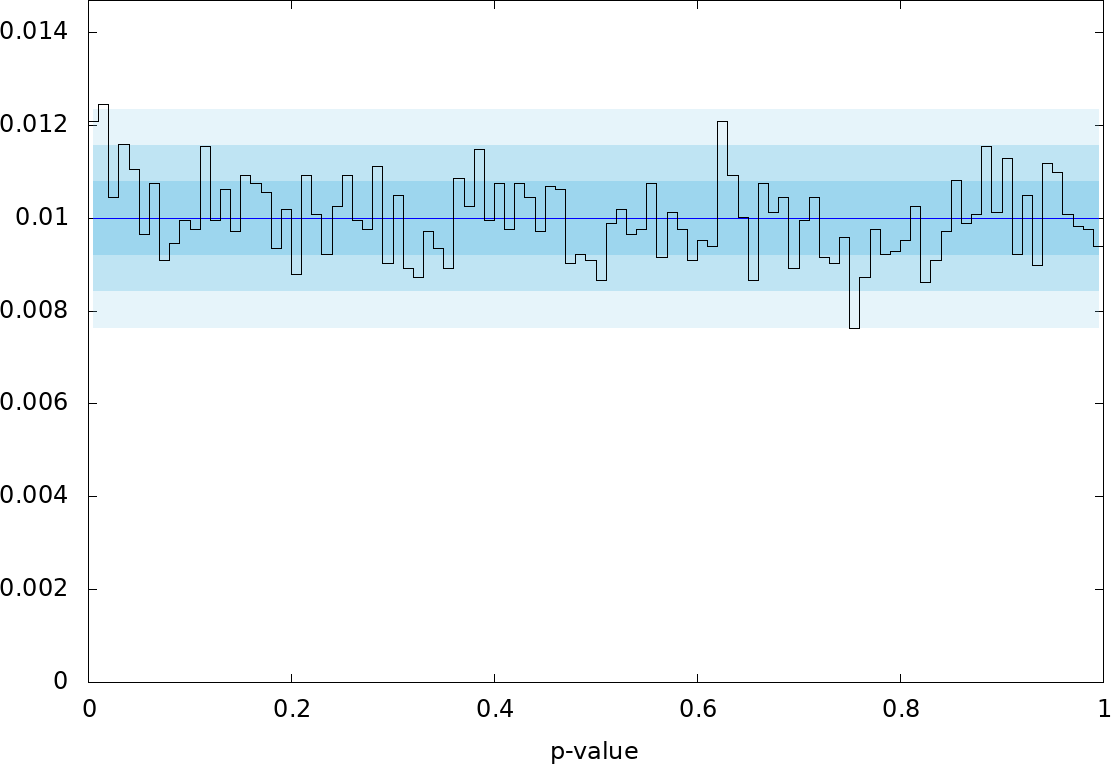}
	\includegraphics[width=\columnwidth]{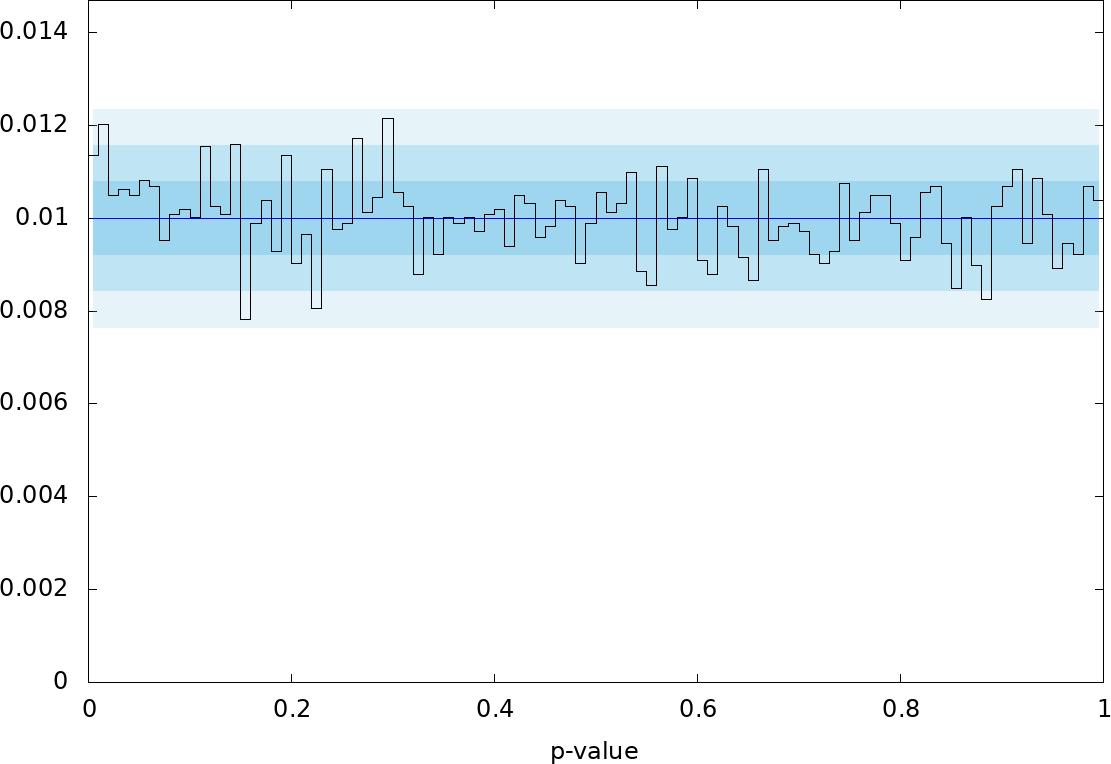}
	\caption{The Anderson-Darling p-value histogram for whitened data from the H (above) and L (below) for the trigger from 2024-04-22 21:35:13.42 UTC (1397856931.42 GPS). The stretch of data in both detectors show deviation from the assumption of stationary Gaussian noise.}
    \label{fig:bad-data3}
\end{figure}

For the trigger at 2024-04-22 21:35:13.42 UTC, the diagnostics are shown in Figs.~\ref{fig:bad-data1}--\ref{fig:bad-data3}. No severe data quality issues are found, although two features can be identified. The H frequency averaged power distribution shows an excess in power, while the L smoothed power fluctuation map exhibits low frequency noise transients, both occurring close to the merger time. This is consistent with the low-latency LVK data quality checks for the corresponding public alert S240422ed, which identified non-stationary noise in both LIGO detectors at a level that did not justify retracting the alert~\cite{abac:2026ssmsearch}. These features together could contribute to the lack of informative parameter estimation results for this trigger.

\begin{figure}[tb]
    \centering
	\includegraphics[width=\columnwidth]{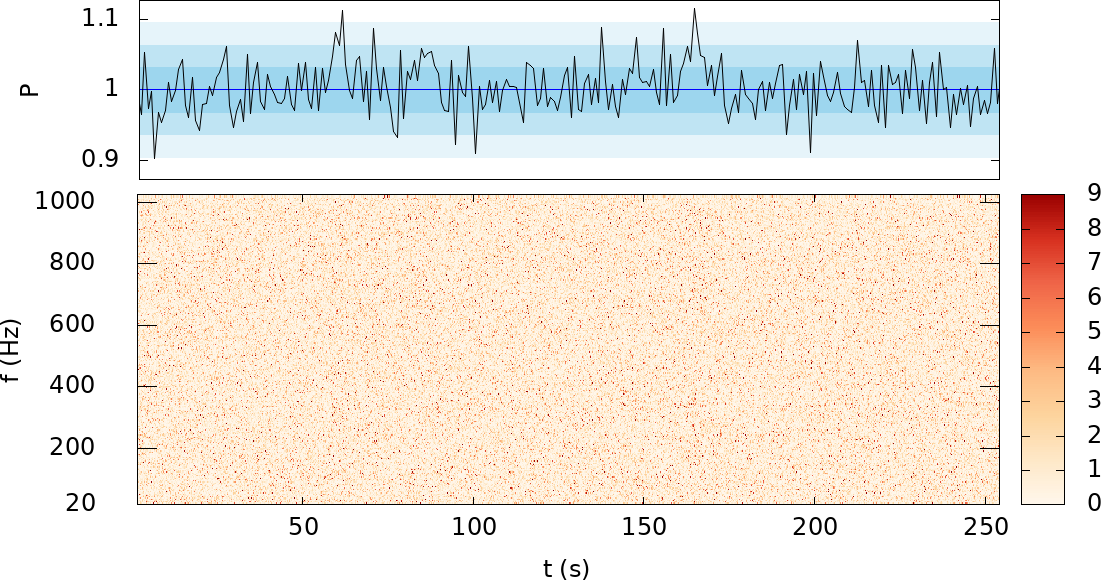}
	\includegraphics[width=\columnwidth]{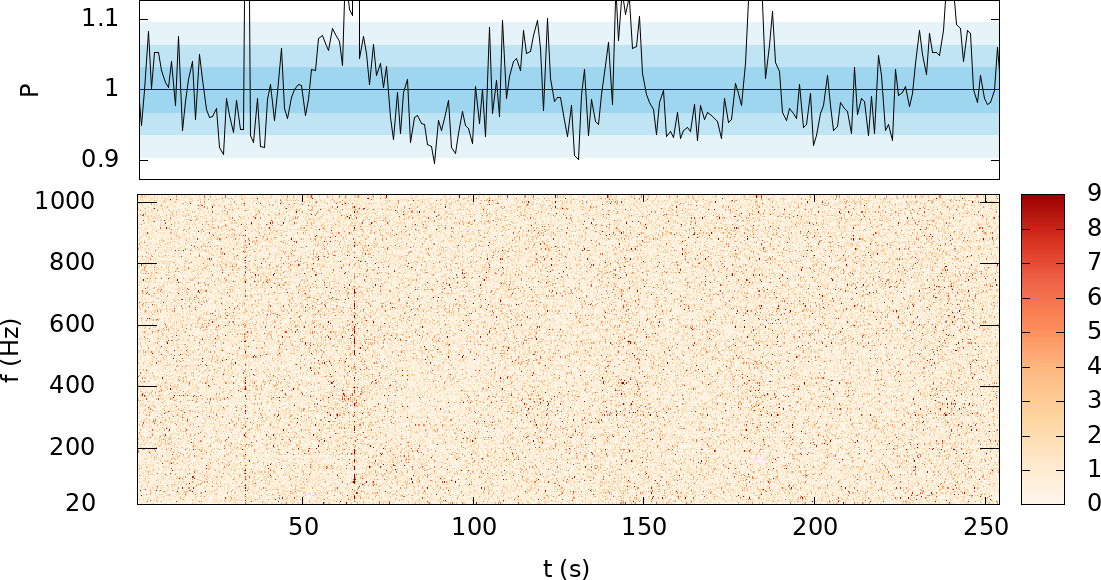}
	\caption{ The WDM power distribution for whitened data from the L (above) and V (below) for the trigger from 2025-01-02 09:44:02.30 UTC.}
    \label{fig:bad-data4}
\end{figure}

\begin{figure}[tb]
    \centering
	\includegraphics[width=\columnwidth]{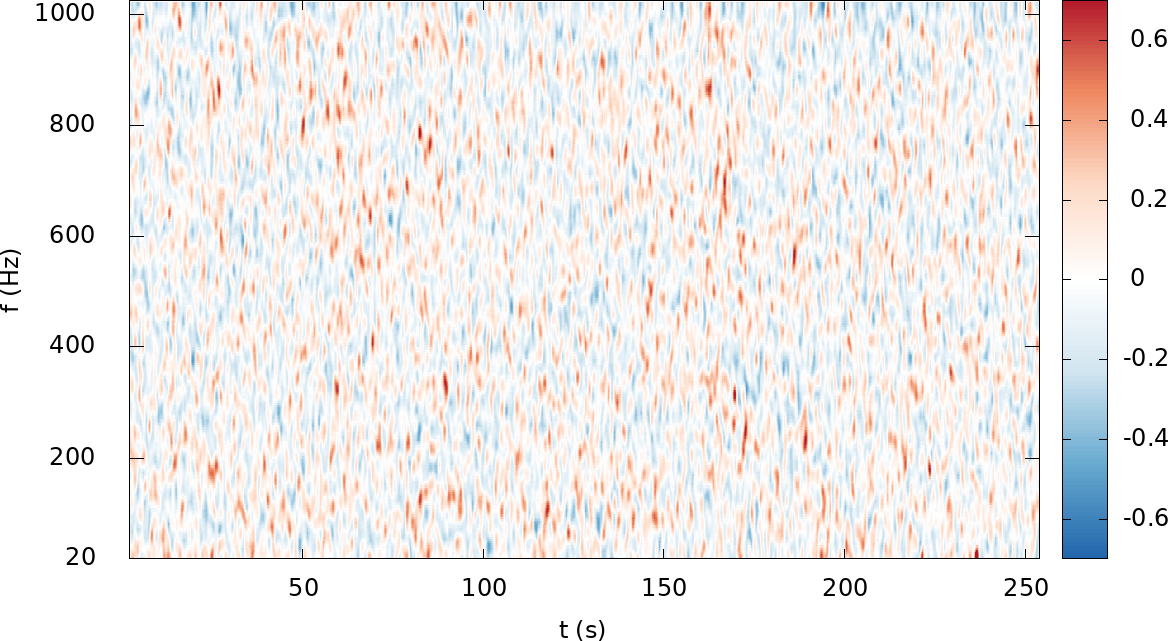}
	\includegraphics[width=\columnwidth]{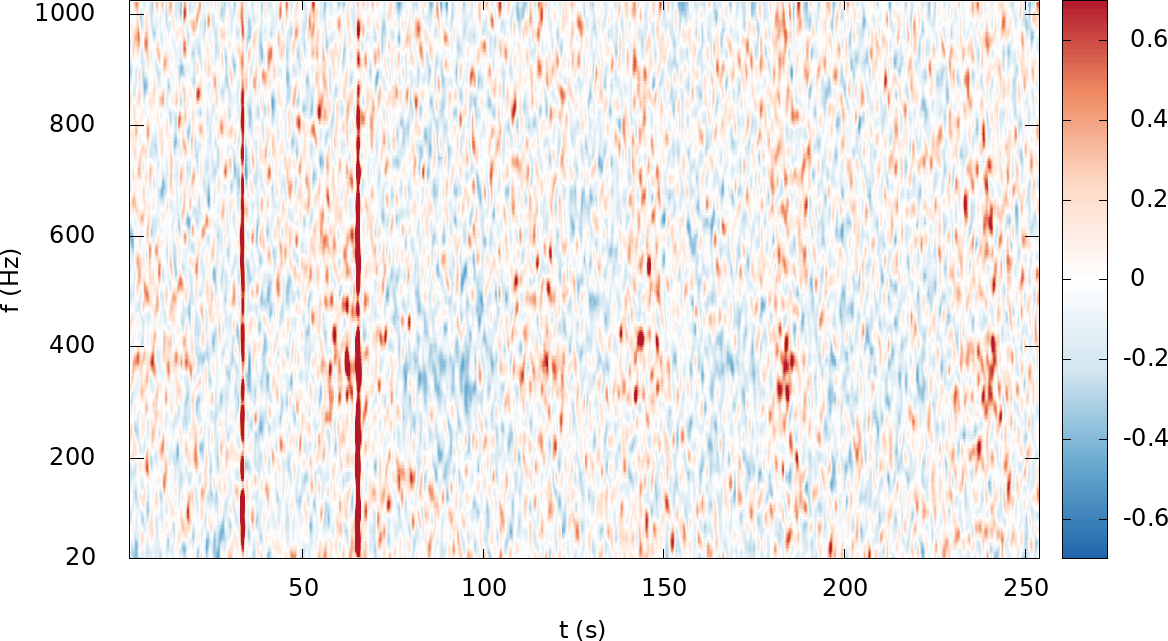}
	\caption{The smoothed WDM power fluctuation map for whitened data from the L (above) and V (below) for the trigger from 2025-01-02 09:44:02.30 UTC.}
    \label{fig:bad-data5}
\end{figure}

\begin{figure}[tb]
    \centering
	\includegraphics[width=\columnwidth]{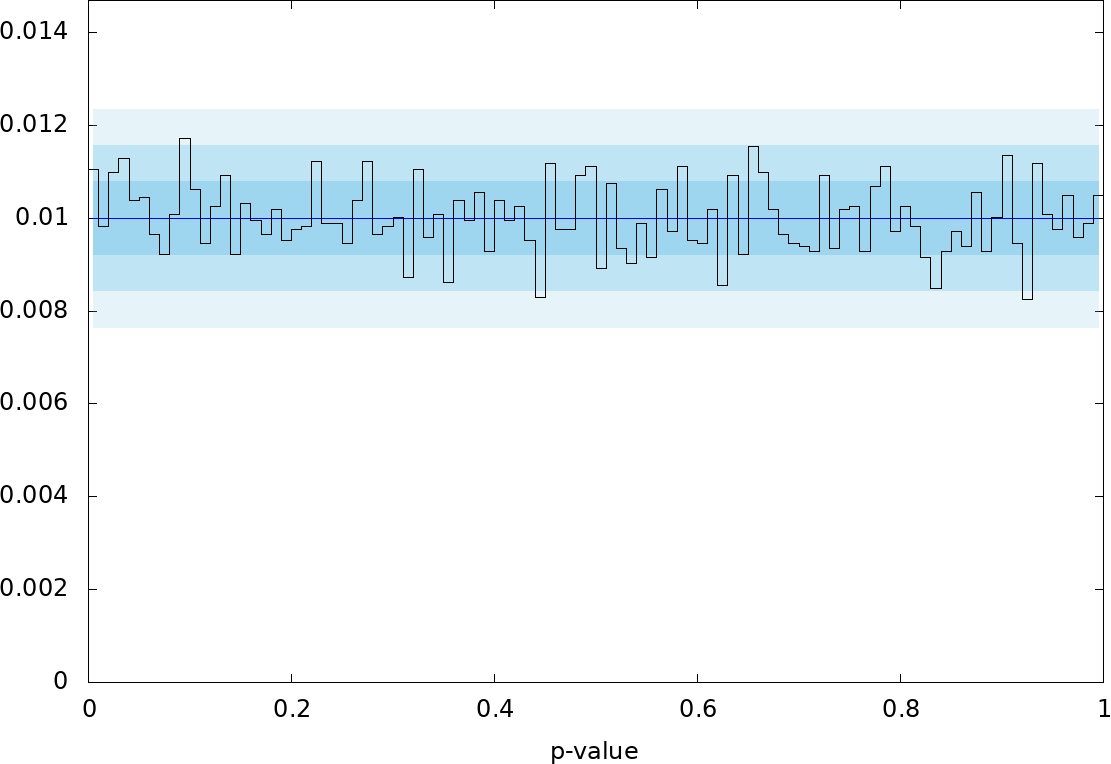}
	\includegraphics[width=\columnwidth]{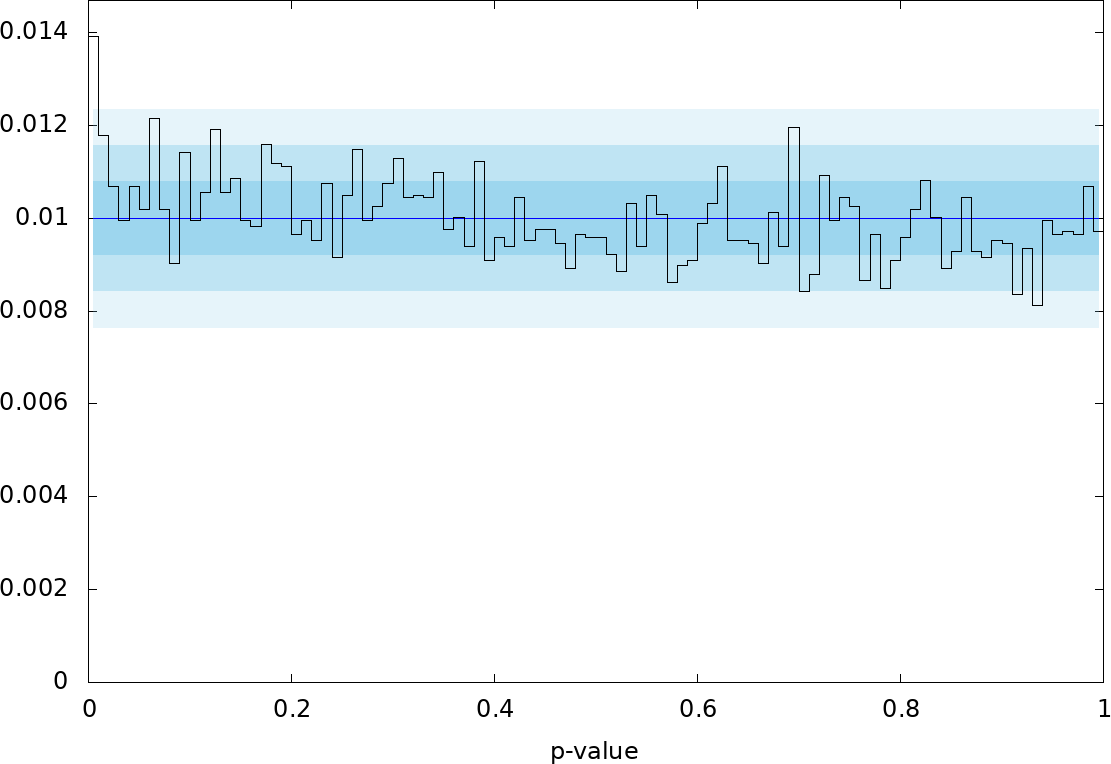}
	\caption{The Anderson-Darling p-value histogram for whitened data from the L (above) and V (below) for the trigger from 2025-01-02 09:44:02.30 UTC.}
    \label{fig:bad-data6}
\end{figure}

For the trigger at 2025-01-02 09:44:02.30 UTC, the diagnostics are shown in Figs.~\ref{fig:bad-data4}--\ref{fig:bad-data6}. While the L data for the trigger exhibit no data quality issues, the V data shows clear problems in most of the diagnostics. The V frequency averaged power distribution shows an excess of power. The smoothed power fluctuation map shows two broadband features at about 35 s and 65 s from the start of the segment which are characteristic of short noise transients. In contrast, the Anderson-Darling $p$-values are within the expected range. These results indicate that the V data is of lower quality compared to L data, which reduces the confidence of the V posterior distributions.

\section{Detector response}\label{sec:antenna}


The trigger at 2025-01-02 09:44:02.30 UTC is particular in that the SNR for V is larger than that for L~\cite{abac:2026ssmsearch}. The SNR for H was also too low to contribute to the MBTA trigger. The binary neutron star inspiral range for V during O4b was a factor of 3 smaller than that of H and L~\cite{LIGOScientific:2026sit}, which also makes the explanation of the SNRs difficult to understand. As such, we look at the implications for the sky position for this trigger with respect to the interferometer response functions~\cite{PhysRevD.46.5250} for H, L and V.

The effective response, $F_{\textup{eff}} = \sqrt{F_+^2 + F_\times^2}$, is independent of the polarization angle, ranges from 0 to 1, and measures the response of a detector to a circularly polarized signal from a given sky location. For a fixed source, the SNR collected by a detector scales with the response and inversely with the noise amplitude. Therefore, a candidate only observed in two of three operating detectors can still be consistent with an astrophysical signal if the third detector had a low response to the source sky location or a high noise level. Evaluating the antenna response provides an independent validation complementing the data quality checks from Sec.~\ref{sec:dq}.

\begin{figure}[tb]
    \centering
	\includegraphics[width=\columnwidth]{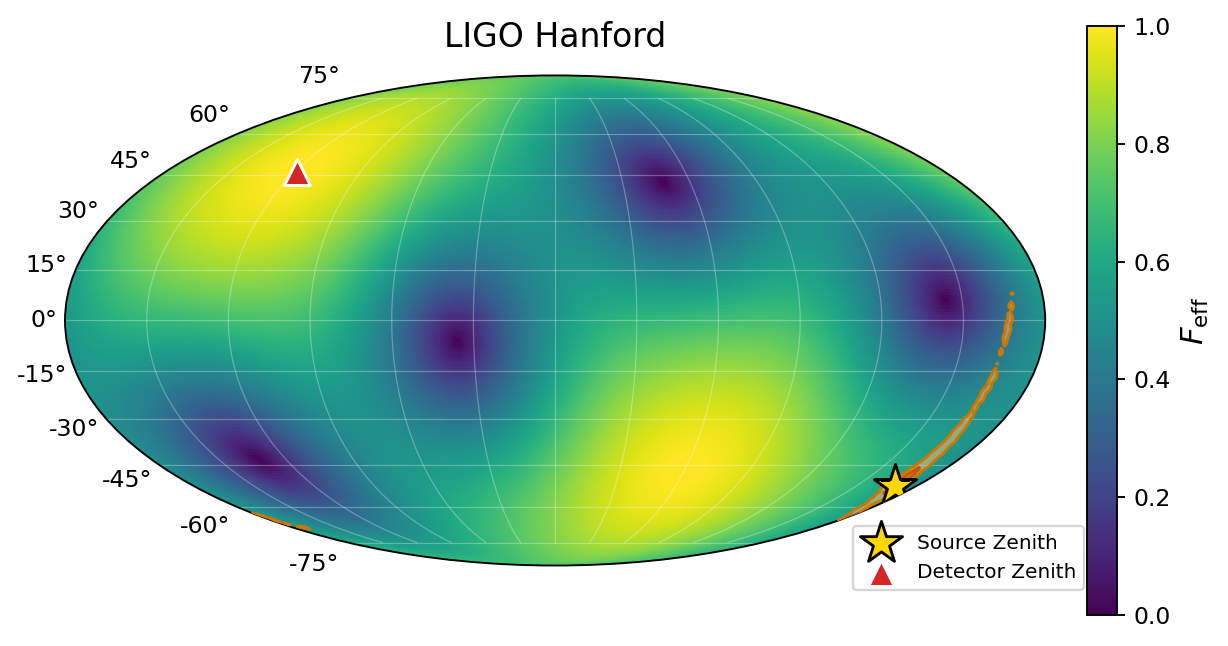}
	\includegraphics[width=\columnwidth]{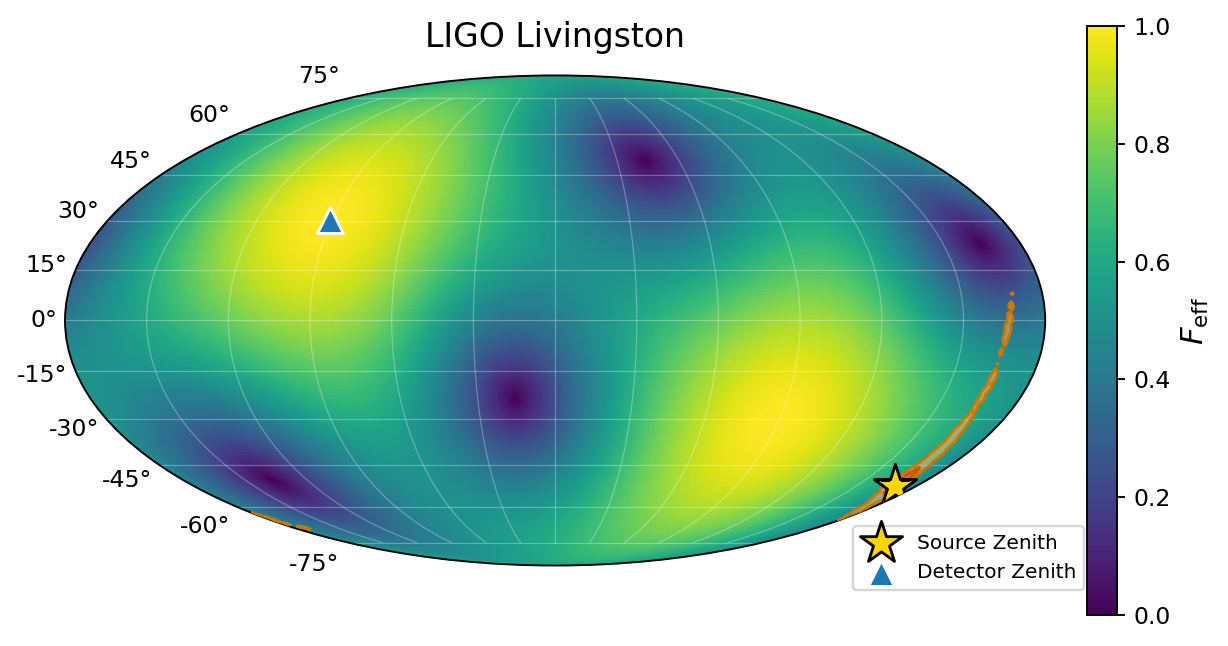}
	\includegraphics[width=\columnwidth]{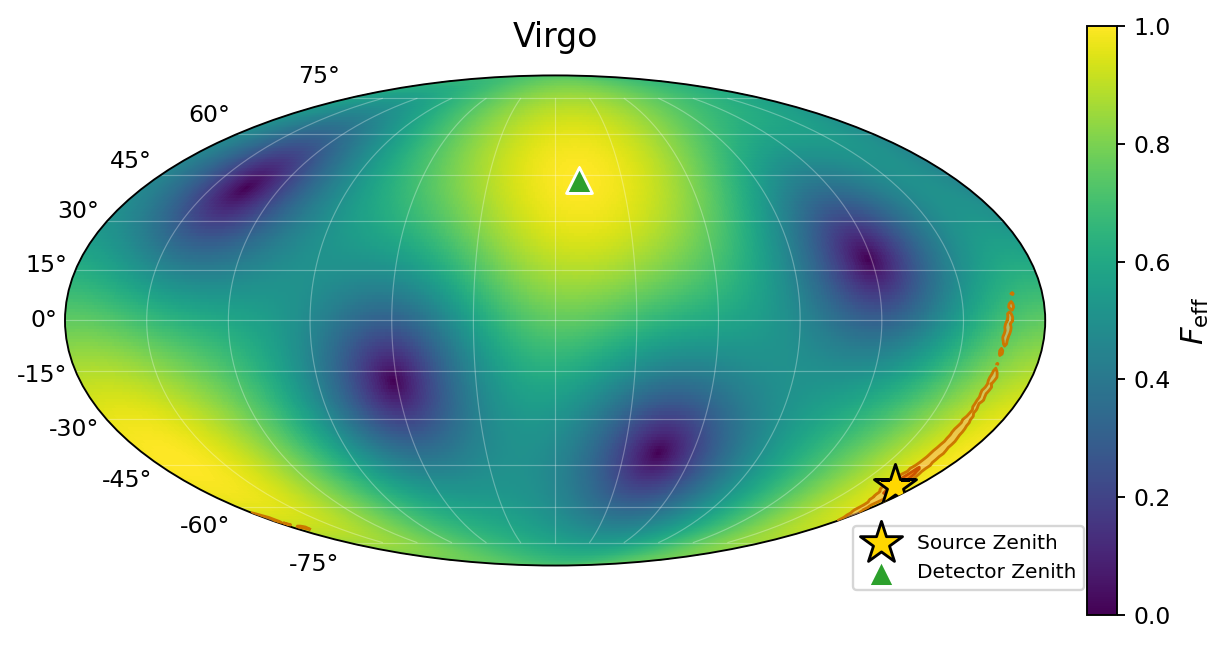}
	\caption{Sky map of the effective antenna response function $F_{\mathrm{eff}}$ for H, L, and V for the 2025-01-02 09:44:02.30 UTC trigger. The star marker indicates the peak posterior sky position.}
    \label{fig:skymap_1419846260}
\end{figure}

The detector response analysis is performed for the trigger at 2025-01-02 09:44:02.30 UTC, since all the three detectors were online but only L and V contributed to its significance~\cite{abac:2026ssmsearch}. Fig.~\ref{fig:skymap_1419846260} shows the effective response of H, L, and V calculated over the whole sky and evaluated at the sky position. The analysis reports the response at the peak pixel of the posterior sky distribution, and the geocentric arrival time delay of the signal at each detector.

The results are given in Table~\ref{tab:antenna}. The sky position at the peak of the posterior distribution is $\alpha = 57.35^\circ$, $\delta = -52.03^\circ$. At this location, the effective response of V is $F_{\rm eff} = 0.959$, which is the largest of the three, approaching the maximum possible value, and is roughly $\approx 1.7$ times greater than the H and L responses ($0.566$ and $0.537$ respectively). Within the $90\%$ credible region, the V response never falls below $0.713$, and is therefore higher than the maximum responses of H, $0.581$, and L, $0.583$, across the entire region.

\begin{table}
\caption{\label{tab:antenna} Antenna response of H, L, and V for the trigger at 2025-01-02 09:44:02.30 UTC at the peak pixel of the sky position inferred by the parameter estimation analysis. $\Delta t_{\rm geo}$ is the arrival time of the signal at each detector minus its arrival time at the geocenter.}
\begin{ruledtabular}
\begin{tabular}{ccccc}
Detector & $F_+$ & $F_\times$ & $F_{\rm eff}$ & $\Delta t_{\rm geo}$ (ms) \\ \hline
H & $0.177$ & $-0.538$ & $0.566^{+0.015}_{-0.157}$  & $9.24$ \\
L & $0.127$ & $0.521$ & $0.537^{+0.046}_{-0.138}$  & $10.47$ \\
V & $-0.951$ & $-0.126$ & $0.959^{+0.008}_{-0.246}$  & $20.35$
\end{tabular}
\end{ruledtabular}
\end{table}

The larger response of V implies a larger expected SNR than in L under equal noise conditions. However, this is counterbalanced by the lower sensitivity of Virgo relative to the LIGO detectors. In contrast, H and L have similar responses and comparable sensitivities. A signal detected in L with an SNR of 5.98 should therefore appear in H with a comparable SNR. However, no corresponding signal is found in H with a SNR exceeding the 4.4 threshold required to contribute to the trigger significance. The absence of the signal in H is not explained by the antenna response of the network, and the V strain is affected by data quality problems described in Sec.~\ref{sec:dq}. Together with the disagreement between the individual V and combined parameter estimation posteriors, these results reduce the believability of the trigger as a real astrophysical signal.

\section{Conclusions}\label{sec:conclusions}

We have studied the three triggers presented by the LVK in their search for sub-solar mass components in compact binary coalescence during observing run O4b~\cite{abac:2026ssmsearch}. These triggers did not have the significance necessary to be reported as detections. We have conducted parameter estimation and data quality studies associated with these triggers, similar to our examination of the LVK O4a triggers that we presented in~\cite{christensen:2026parameter}. In addition, for the trigger observed in L and V rather than the two LIGO detectors, we have examined the antenna response of the detector network.

For the trigger at 2024-04-22 21:35:13.42 UTC we were unable to generate parameter that resembled the values reported from the signal search, even after modifying the priors. In addition, the data quality analysis shows an excess of power in H and low frequency noise transients in L close to the merger time, which is consistent with the non stationary noise identified in the low latency data quality checks of LVK. This is likely a trigger produced by detector noise.

For the trigger at 2025-01-02 09:44:02.30 UTC, the combined L-V inference recovers parameter values close to those of the search template. However, the analysis of the V data gives a larger primary mass and smaller secondary mass which results in a more asymmetric binary than in the combined analysis. Moreover, the V data are contaminated by short noise transients, whereas the L data exhibit no data quality issues. Furthermore, the network antenna response at the sky position inferred from parameter estimation does not provide an explanation for the absence of the signal in H, as the response of H is similar to that of L, and V has the largest response of the three detectors. We therefore consider this trigger more likely to be of instrumental origin than of astrophysical origin.

The trigger at 2024-12-29 13:52:36.83 UTC is the only one of the three that appears consistent with an astrophysical signal. The recovered parameter values agree closely with those of the search template, the single detector analysis of H and L are consistent with the joint results, the SNR$^2$ accumulation with frequency follows the expectation for a compact binary coalescence, and the data are of good quality. The network SNR of 9.17 lies above the threshold of $\sim 7.8$ found in the signal injection study as necessary to recover a sub-solar mass signal. If this trigger were real, it would correspond to a binary with a sub-solar mass secondary component of $m_2 \sim 0.43 \, \textup{M}_\odot$ and a primary component of $m_1 \sim 1.13 \, \textup{M}_\odot$ whose credible interval does not exclude a sub-solar mass value. However, its false alarm rate of 0.0043 yr$^{-1}$ corresponds to a significance of only 2.8 standard deviations before accounting for a trials factor. Additionally, the trigger was found with a significant false alarm rate only by MBTA, while GstLAL and PyCBC report false alarm rates consistent with noise~\cite{abac:2026ssmsearch}.


Our analysis does not provide an improved detection statistic. If any of these triggers were real, similar events should be observed with higher significance as detector sensitivities improve and more data are collected, such as during the O4c run and future observing runs. Future analyses of sub-solar mass candidates should combine these tools with searches for tidal effects and population modelling in order to distinguish primordial black holes from neutron stars or other exotic compact objects.

\begin{acknowledgments}
This material is based upon work supported by NSF’s LIGO Laboratory which is a major facility fully funded by the National Science Foundation. This research has made use of data~\cite{KAGRA:2023pio,LIGOScientific:2025snk} or software obtained from the Gravitational Wave Open Science Center (gwosc.org), a service of the LIGO Scientific Collaboration, the Virgo Collaboration, and KAGRA. This material is based upon work supported by NSF's LIGO Laboratory which is a major facility fully funded by the National Science Foundation, as well as the Science and Technology Facilities Council (STFC) of the United Kingdom, the Max-Planck-Society (MPS), and the State of Niedersachsen/Germany for support of the construction of Advanced LIGO and construction and operation of the GEO600 detector. Additional support for Advanced LIGO was provided by the Australian Research Council. Virgo is funded, through the European Gravitational Observatory (EGO), by the French Centre National de Recherche Scientifique (CNRS), the Italian Istituto Nazionale di Fisica Nucleare (INFN) and the Dutch Nikhef, with contributions by institutions from Belgium, Germany, Greece, Hungary, Ireland, Japan, Monaco, Poland, Portugal, Spain. KAGRA is supported by Ministry of Education, Culture, Sports, Science and Technology (MEXT), Japan Society for the Promotion of Science (JSPS) in Japan; National Research Foundation (NRF) and Ministry of Science and ICT (MSIT) in Korea; Academia Sinica (AS) and National Science and Technology Council (NSTC) in Taiwan.

The authors are grateful for computational resources provided by the LIGO Laboratory and supported by the National Science Foundation Grants PHY-0757058 and PHY-0823459. Neil Cornish acknowledges NSF award PHY2513363 and Simons Foundation award SFI-MPS-BH-00012593-04. Mairi Sakellariadou acknowledges support from the Science and Technology Facility Council (STFC), UK, under the research grant ST/X000753/1. This work was supported by the French government through the France 2030 investment plan managed by the National Research Agency (ANR), as part of the Initiative of Excellence of Université Côte d’Azur under reference number ANR-15-IDEX-01. We thank Gonzalo Morrás, Khun Phukon and Viola Sordini for their comments. This manuscript was assigned LIGO-Document number LIGO-P2600631.
\end{acknowledgments}

\bibliography{apssamp}

\end{document}